\documentclass[aps,prx,12pt,superscriptaddress]{revtex4-2}
\usepackage{graphicx}
\usepackage{bm}
\usepackage{mathrsfs}
\usepackage{amsmath}
\usepackage{amsfonts}
\usepackage[colorlinks=true,citecolor=blue,urlcolor=blue,linkcolor=black,pdfstartview=FitH,bookmarksopen]{hyperref}
\hypersetup{pdftitle={Quantum Dynamics and Geometry of Fermi Surfaces},pdfauthor={Yi-Hsien Du}}
\newcommand\vareps{\varepsilon}

\newcommand\x{\mathbf{x}}
\newcommand\y{\mathbf{y}}
\newcommand\q{\mathbf{q}}

\newcommand\<\langle
\renewcommand\>\rangle

\newcommand{\be}{\begin{equation}}
\newcommand{\ee}{\end{equation}}
\newcommand{\bea}{\begin{eqnarray}}
\newcommand{\eea}{\end{eqnarray}}
\newcommand{\ie}{\begin{equation}\begin{aligned}}
\newcommand{\fe}{\end{aligned}\end{equation}}

\newcommand\p{\mathbf{p}}

\newcommand\R{\mathbf{R}}

\newcommand{\vect}[1]{{\mathbf #1}}
\usepackage{xcolor}
\usepackage{comment}
\usepackage{amssymb}
\DeclareMathOperator{\Tr}{Tr}

\begin{document}

\title{Quantum Dynamics and Geometry of Fermi Surfaces}

\author{Yi-Hsien Du}
\email[Electronic address:$~~$]{yhdu@mit.edu}
\affiliation{Department of Physics, Massachusetts Institute of Technology, Massachusetts 02139, USA}

\begin{abstract}
We present a microscopic theory of Fermi surface dynamics in arbitrary spatial dimensions. We reveal a hidden mixed noncommutative structure and show how quantum effects can enter the leading long-wavelength response at large angular momentum. From the fermionic partition function, we derive a nonlinear bosonic action for a smooth Fermi surface of arbitrary shape. The coordinates transverse to the Fermi velocity are conjugate to the tangential components of momentum. In two dimensions, area-preserving diffeomorphisms of this transverse phase space constitute a gauge symmetry of the semiclassical action. We calculate the response of a Fermi-surface wave to the $\ell$th angular harmonic of the dispersion. Summing the leading terms at large $|\ell|$, we find that a finite difference replaces the transverse derivative in kinetic theory. The distance in real space probed by an angular harmonic depends on its order and on the local geometry of the Fermi surface. For a circular Fermi surface of radius $k_F$, this distance reduces to $|\ell|/k_F$, so that the gradient expansion at wave number $q$ is controlled by $|\ell|q/k_F$. We discuss the implications of our theory for crystalline metals and propose an experiment with ultracold atoms to probe these quantum effects.
\end{abstract}
\maketitle
\tableofcontents

\section{Introduction}

At zero temperature, Landau's kinetic equation describes the evolution of the shape of the Fermi surface in a collisionless Fermi liquid. The idea of bosonization~\cite{haldane,castro} is to take this shape as the dynamical variable of a field theory~\cite{ref3,ref1}. The bosonic field depends on a point on the Fermi surface as well as on position $\x$ and time $t$. For an isotropic system in two dimensions one can expand the field in angular harmonics. These harmonics play an important role in the theory of rotons in an anyon superfluid~\cite{rotons} and in the kinetic theory of fermions coupled to a gauge field~\cite{kfwl,sslee,klw}.

In our formulation of nonlinear bosonization~\cite{ref1,duthesis} we used the fact that the quasiparticle distribution evolves by a canonical transformation in phase space. By parametrizing this transformation in terms of a bosonic field we obtained an action for the Fermi liquid and calculated, in particular, the three-point function of the density from tree-level Feynman diagrams. In that calculation we kept only the leading terms in an expansion in spatial derivatives.

In this paper, we derive a nonlinear bosonic action for a Fermi surface of arbitrary shape directly from the fermionic partition function. The gauge symmetry of the action follows from the freedom to choose a basis for the occupied orbitals. A unitary transformation among these orbitals leaves the Fermi sea unchanged up to a phase. Applied to a deformed Fermi sea, the same transformation can change its shape. We show how the algebra of these transformations follows from a mixed noncommutativity between position transverse to the Fermi velocity and momentum along the Fermi surface.

One consequence of this algebra is that the long-wavelength expansion is nonuniform in angular momentum. Consider a two-dimensional gas with a circular Fermi surface. Let $\p$ be the momentum of a fermion, $p=|\p|$ its magnitude and $\theta$ its polar angle. We set $\hbar=1$, so that the Fermi momentum equals the Fermi wave number $k_F$. The Fermi surface is given by $p=k_F$.

A Fermi-surface wave with wave vector $\q$ and wave number $q=|\q|$ mixes two plane waves whose momenta differ by $\q$. Denoting their mean momentum by $\p$, we write the two momenta as $\p_\pm=\p\pm\q/2$. We perturb the single-particle dispersion $\epsilon(\p)$ by a spatially uniform term $\delta\epsilon(t,\p)=a(t)F(\p)$, where $a(t)$ is the time-dependent amplitude and $F(\p)=\sin(\ell\theta)$ is an angular harmonic of integer order $\ell$. The two plane waves generally acquire different phases. Near the Fermi surface the angle between their momenta is of order $q/k_F$ or smaller. For sufficiently large $|\ell|$ the change in $\ell\theta$ can be of order unity at $q\ll k_F$.

\begin{figure}[!t]
\centering
\includegraphics[width=.75\linewidth]{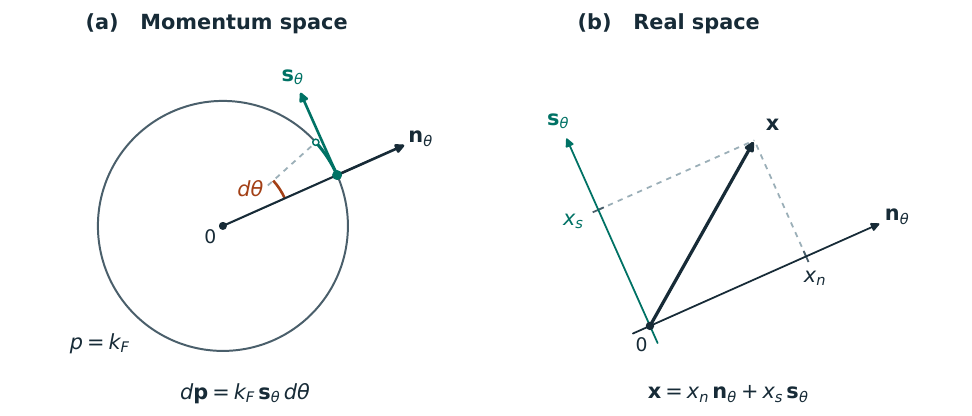}
\caption{(a) The unit normal $\vect n_\theta$ and tangent $\vect s_\theta$ at momentum $\p=k_F\vect n_\theta$ on a circular Fermi surface of radius $k_F$. (b) Longitudinal and transverse components $x_n$ and $x_s$ of position $\x$.}
\label{fig:coordinates}
\end{figure}

Let $\vect n_\theta=(\cos\theta,\sin\theta)$ be the outward unit normal to the Fermi surface at polar angle $\theta$ and $\vect s_\theta=\partial_\theta\vect n_\theta$ the unit tangent. Resolving the position $\x$ along these directions gives the longitudinal coordinate $x_n=\vect n_\theta\cdot\x$ and the transverse coordinate $x_s=\vect s_\theta\cdot\x$, see Fig.~\ref{fig:coordinates}. As we move along the Fermi surface, the momentum $\p=k_F\vect n_\theta$ changes by $d\p=k_F\vect s_\theta\,d\theta$. The corresponding change in the phase of a plane wave is $\x\cdot d\p=k_F x_s\,d\theta$.

In momentum space the longitudinal and transverse position operators are $\hat x_n=i(\partial_p+\frac{1}{2p})$ and $\hat x_s=\frac{i}{p}\partial_\theta$ [Eq.~\eqref{eq:ops}]. For two operators $\hat G$ and $\hat F$ we denote their commutator by $[\hat G,\hat F]=\hat G\hat F-\hat F\hat G$. With $p$ and $\theta$ acting by multiplication we have locally
\begin{equation}\label{eq:intro}
    [\hat x_s,\,p]=[\theta,\,p]=0~, \qquad
    [\hat x_s,\,\theta]=\frac{i}{p}~, \qquad
    [\hat x_n,\,\hat x_s]=-\frac{i}{p}\hat x_s~.
\end{equation}
The last commutator follows from $\hat x_s=-L_z/p$, where $L_z=-i\partial_\theta$ is the angular momentum.

At zero magnetic field a fermion moves along a straight line with direction $\vect n_\theta$ and signed transverse offset $x_s$. The space of oriented lines $(x_s,\theta)$ has the guiding-center algebra of a Landau level on a cylinder, with one state per area $2\pi/k_F$. We write $\{G,F\}$ for the Poisson bracket of two phase-space functions $G$ and $F$, with $\{x_n,p\}=1$ [Eq.~\eqref{eq:canonical-poisson}]. In Sec.~\ref{sec:wave-berry} we obtain $\{x_s,\theta\}=1/k_F$ as the zero-field limit of the guiding-center bracket (see also Ref.~\cite{chen}).

By Eq.~\eqref{eq:intro}, $e^{i\ell\theta}$ translates a wave packet at $p=k_F$ by $-\ell/k_F$ in the transverse direction. Let $\delta k_F$ be the normal displacement of the Fermi surface in the incident wave. A perturbation of integrated strength $a=\int dt\,a(t)$ changes this displacement by $\delta_F k_F$. At $\theta=0$, to first order in $a$ and $\delta k_F$, we find in the limit $q/k_F\to0$ at fixed $\ell q/k_F$
\begin{equation}\label{eq:intro-difference}
    \frac{\delta_F k_F}{a}
        = \delta k_F\!\left(x_s-\frac{\ell}{2k_F}\right)
        -\delta k_F\!\left(x_s+\frac{\ell}{2k_F}\right)~.
\end{equation}
Let $q_s=\vect s_\theta\cdot\q$ be the transverse wave number and $\partial_s=\partial/\partial x_s$ the spatial derivative at fixed $x_n$ and $\theta$. We recover the kinetic result $-\frac{\ell}{k_F}\partial_s\delta k_F$ for $|\ell q_s|\ll k_F$. The two points in Eq.~\eqref{eq:intro-difference} are separated by $|\ell|/k_F$. At $|\ell q_s|=2\pi k_F$ this distance equals the transverse wavelength $2\pi/|q_s|$ and the two contributions cancel.

\begin{figure}[!t]
\centering
\includegraphics[width=.63\linewidth]{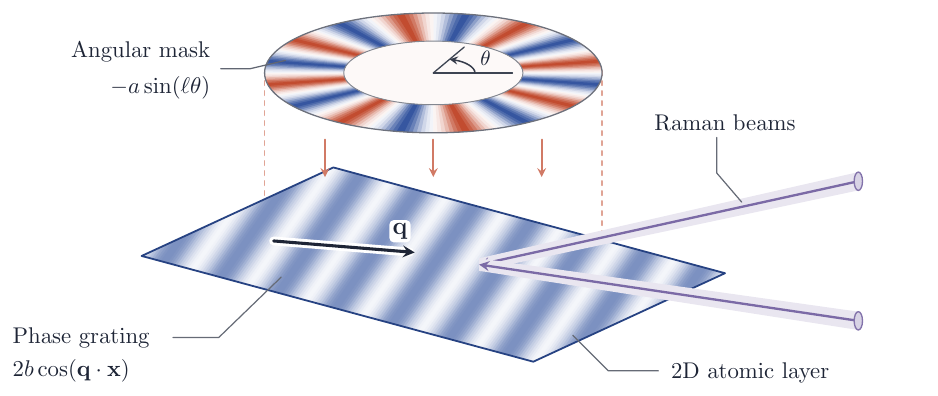}
\caption{A grating imprints the phase $2b\cos(\q\cdot\x)$, with amplitude $2b$ and wave vector $\q$. A quarter period in an isotropic harmonic trap maps momentum to position, so the mask imprints $-a\sin(\ell\theta)$ in momentum space. Raman beams can resolve the phase lag~\cite{raman}.}
\label{fig:experiment}
\end{figure}

\begin{samepage}
Our main results are as follows.\nopagebreak[4]

\textit{Microscopic derivation of nonlinear bosonization.} We derive the action from a coherent-state representation of the fermionic partition function. The Wess-Zumino-Witten term is the sum of the Berry phases of the occupied orbitals. To leading order in gradients the normal displacement is the derivative of the bosonic field along the Fermi velocity.
\end{samepage}

\textit{Mixed noncommutativity and gauge symmetry.} In $d$ spatial dimensions we find $d-1$ transverse conjugate pairs. In two dimensions, area-preserving diffeomorphisms (APDs) of this phase space act as gauge transformations in the semiclassical theory. Let $\hat f_0$ project onto the occupied orbitals of the ground state. A unitary transformation $U$ prepares a wave with one-particle density matrix $U\hat f_0U^{-1}$. For any unitary $V$ preserving $\hat f_0$, right multiplication $U\to UV$ leaves this matrix invariant and changes the action by a boundary term. Left multiplication $U\to VU$ generally changes the wave.

\textit{Quantum corrections at large angular momentum.} For the angular harmonic $e^{i\ell\theta}$ and the transverse Fourier mode $e^{iq_s x_s}$ the quantum deformation of the APD algebra replaces $\ell q_s/k_F$ by $2\sin\bigl(\frac{\ell q_s}{2k_F}\bigr)$, giving Eq.~\eqref{eq:intro-difference}. For a general contour of local curvature $\kappa$ the separation is $|\ell\kappa|$ when $\theta$ is the normal angle and $F$ is constant along each normal. We propose to measure the phase lag between two momentum states separated by $\q$ using ultracold atoms, see Fig.~\ref{fig:experiment}.

The paper is organized as follows. We derive the action and the wave equation in Secs.~\ref{sec:micro} and~\ref{sec:wave}, and the mixed algebra in two and higher dimensions in Secs.~\ref{sec:mixed} and~\ref{sec:higher}. We calculate the response at large angular momentum in Sec.~\ref{sec:response} and discuss the fuzzy sphere in Sec.~\ref{sec:sphere}. We conclude in Sec.~\ref{sec:outlook}.

\section{Microscopic theory}\label{sec:micro}

Given the energy of a deformed Fermi surface, one still needs to know the Berry phase acquired by the many-body state in the course of the deformation. In Ref.~\cite{ref1} we obtained this term in the action from the algebra of canonical transformations. Here we derive it directly from the fermionic partition function. Since the Berry phase for a given path of Slater determinants is independent of the Hamiltonian, it suffices to consider free fermions.

Consider $N$ spinless fermions in $d$ spatial dimensions. Let $|a\>$, $a=1,\ldots,L$, be an orthonormal basis of single-particle orbitals. With $\delta_{ab}$ denoting the Kronecker delta, the creation and annihilation operators $\psi_a^\dagger$ and $\psi_a$ obey $\psi_a\psi_b^\dagger+\psi_b^\dagger\psi_a=\delta_{ab}$. We sum over repeated orbital and spatial indices.

The single-particle Hamiltonian $\epsilon$ has matrix elements $\epsilon_{ab}=\<a|\epsilon|b\>$. We denote the single-particle and $N$-particle traces by $\Tr$ and $\Tr_N$, respectively. We set the Boltzmann constant $k_B=1$ and denote the temperature by $T$ and its inverse by $\beta=1/T$. The canonical partition function $Z_N$ and the many-body Hamiltonian $H$ are
\begin{equation}\label{eq:ZN}
    Z_N = \Tr_N e^{-\beta H}~, \qquad H = \psi_a^\dagger\epsilon_{ab}\psi_b~.
\end{equation}
Let $\epsilon_a$ denote the single-particle energies. Introducing the fugacity $\zeta$ and summing over $N$ gives a factor $1+\zeta e^{-\beta\epsilon_a}$ for each energy eigenstate. Thus (cf.~Ref.~\cite{levitov})
\begin{equation}\label{eq:canonical-free}
    \sum_{N=0}^L \zeta^N Z_N
        = \prod_{a=1}^L\left(1+\zeta e^{-\beta\epsilon_a}\right)
        = \det\!\left(1+\zeta e^{-\beta\epsilon}\right)~.
\end{equation}
Let $1_N$ denote the identity in the $N$-particle sector. Setting $\beta=0$ and comparing coefficients of $\zeta^N$ gives $\Tr_N 1_N=\binom{L}{N}$. This factor fixes the coherent-state measure.

\subsection{Coherent states}

As coherent states we take the Slater determinants of $N$ fermions. Up to a phase each is specified by an $N$-dimensional subspace of the single-particle Hilbert space. We choose the ground state $|GS\>$ as our reference state. Let $|0\>$ be the fermion vacuum and define $\hat f_0$ as the projector onto the occupied orbitals. We order the energy eigenstates by increasing energy. Summing over the occupied orbitals $i=1,\ldots,N$, we have
\begin{equation}\label{eq:GS}
    |GS\> = \psi_1^\dagger\cdots\psi_N^\dagger|0\>~, \qquad \hat f_0 = |i\>\<i|~.
\end{equation}
Let $\Theta$ denote the step function. If the chemical potential $\mu$ lies strictly between $\epsilon_N$ and $\epsilon_{N+1}$, then $\hat f_0=\Theta(\mu-\epsilon)$. For a partially filled degenerate level one has to specify the occupied subspace separately. We use the same reference projector at finite temperature.

In the position basis $|\x\>$ the fermion annihilation field is $\psi(\x)=\<\x|a\>\psi_a$. Let $\hat\phi$ be the Hermitian generator of a single-particle unitary transformation, with matrix elements $\phi_{ab}=\<a|\hat\phi|b\>$ and position-space kernel $\phi(\x,\y)=\<\x|\hat\phi|\y\>$ between positions $\y$ and $\x$. In terms of the bilocal fermion density $\mathcal O(\x,\y)$ the corresponding many-body generator $\mathcal O_\phi$ is
\begin{equation}\label{eq:bilocal}
    \begin{split}
        \mathcal{O}_\phi &= \psi_a^\dagger\phi_{ab}\psi_b = \int d^dx\,d^dy\,\phi(\x,\y)\mathcal{O}(\x,\y)~, \\
        \mathcal{O}(\x,\y) &= \psi^\dagger(\x)\psi(\y)~.
    \end{split}
\end{equation}
The single-particle unitary transformation $U=e^{i\hat\phi}$ has matrix elements $U_{ai}=\<a|U|i\>$. Since $[\mathcal O_\phi,\psi_b^\dagger]=\psi_a^\dagger\phi_{ab}$, the transformation $e^{i\mathcal O_\phi}$ takes each occupied orbital $|i\>$ into $U|i\>$. The resulting Slater determinant $|\phi\>$ is
\begin{equation}\label{eq:detstate}
    |\phi\> = e^{i\mathcal O_\phi}|GS\> = \prod_{i=1}^N \big(\psi_a^\dagger U_{ai}\big)|0\>~.
\end{equation}
In this way one obtains all Slater determinants, with the single-particle density matrix $\hat f$ given by the projector onto the span of the $U|i\>$,
\begin{equation}\label{eq:state}
    \<a|\hat f|b\> = \<\phi|\psi_b^\dagger\psi_a|\phi\> = U_{ai}U_{bi}^*~, \qquad
    \hat f = U\hat f_0 U^{-1}~.
\end{equation}
Thus $\hat f^2=\hat f$ and $\Tr\hat f=N$. For any single-particle operator $\hat F$ the bilinear $\mathcal O_F=\psi_a^\dagger\<a|\hat F|b\>\psi_b$ has expectation value $\Tr(\hat f\hat F)$.

\textit{Gauge redundancy.} The choice of $U$ for a given $\hat f$ is not unique. Indeed, any unitary transformation $V$ preserving the occupied subspace leaves $\hat f_0$ invariant, so that
\begin{equation}\label{eq:right-gauge}
    (UV)\hat f_0(UV)^{-1} = U\hat f_0U^{-1}~.
\end{equation}
Conversely, if two transformations $U$ and $U'$ give the same $\hat f$, then $V=U^{-1}U'$ acts separately on the occupied and empty subspaces. The gauge group acting by right multiplication is therefore $U(N)\times U(L-N)$, the product of the unitary groups on the two subspaces. Let $\hat\lambda$ be a Hermitian generator with matrix elements $\lambda_{ab}=\<a|\hat\lambda|b\>$. The infinitesimal change $U\to Ue^{-i\hat\lambda}$ induces a variation of the density matrix,
\begin{equation}\label{eq:gauge-physical}
    \delta\hat f = -iU[\hat\lambda,\,\hat f_0]U^{-1}~.
\end{equation}
Let $n_a$ be the occupation of orbital $a$ in $|GS\>$. Since $[\hat\lambda,\hat f_0]_{ab}=(n_b-n_a)\lambda_{ab}$, only matrix elements connecting an occupied orbital to an empty one change $\hat f$. A gauge generator has vanishing matrix elements between these two subspaces.

\subsection{The partition function and the action}

We average $|\phi\>\<\phi|$ over the unitary group $U(L)$ with invariant measure $dU$ normalized to $\int dU=1$. Invariance under independent changes of phase of the orbitals makes the average diagonal in the occupation number basis. Permutation symmetry makes all diagonal elements equal. Taking the trace fixes the coherent-state measure $D\phi$ in the resolution of the identity,
\begin{equation}\label{eq:identity}
    1_N = \int D\phi\,|\phi\>\<\phi|~, \qquad D\phi = (\Tr_N 1_N)\,dU~.
\end{equation}
Since $|\phi\>\<\phi|$ is invariant under $U\to UV$, the integral over $V$ simply gives one. A change of reference state amounts to a change of integration variable in $U(L)$.

To derive the real-time action we insert the evolution operator for a time $t_f$ in the thermal trace. Divide $t_f$ into $N_t$ intervals of length $\delta t=t_f/N_t$ and denote the coherent state at time $j\delta t$ by $|\phi_j\>$. Inserting Eq.~\eqref{eq:identity} at each time slice gives
\begin{equation}\label{eq:time}
    \Tr_N\!\left(e^{-\beta H}e^{-iHt_f}\right) = \int\prod_{j=0}^{N_t}D\phi_j\,
        \<\phi_0|e^{-\beta H}|\phi_{N_t}\>
        \prod_{j=0}^{N_t-1}\<\phi_{j+1}|e^{-iH\delta t}|\phi_j\>~.
\end{equation}
Only the first matrix element depends on temperature. Let $U_j=e^{i\hat\phi_j}$, and write $U=U_j$, $U'=U_{j+1}$ for two successive transformations, with corresponding states $|\phi\>$ and $|\phi'\>$. Label the occupied reference orbitals by $i,k=1,\ldots,N$. Each occupied orbital $U|k\>$ evolves into $e^{-i\epsilon\delta t}U|k\>$. The overlap of the Slater determinants is
\begin{equation}\label{eq:link}
    \<\phi'|e^{-iH\delta t}|\phi\> = \det\!\left[\<i|(U')^{-1}e^{-i\epsilon\delta t}U|k\>\right]~,
\end{equation}
where the determinant is taken over the occupied reference orbitals. The thermal matrix element in Eq.~\eqref{eq:time} is the same determinant with $(U',U)=(U_0,U_{N_t})$ and $i\delta t$ replaced by $\beta$. At $t_f=0$ a single insertion gives
\begin{equation}\label{eq:znphi}
    Z_N = \int D\phi\,\det\!\left[\<i|U^{-1}e^{-\beta\epsilon}U|k\>\right]~.
\end{equation}
Expanding the determinant in the energy eigenbasis, we find for each set of $N$ orbitals the Boltzmann factor times the squared overlap of the corresponding state with $|\phi\>$. By Eq.~\eqref{eq:identity} the integral of the latter is one, as required by Eq.~\eqref{eq:canonical-free}.

For a smooth path $U(t)$ we expand the matrix in Eq.~\eqref{eq:link} with the time derivative $\partial_t$ acting on $U(t)$,
\begin{equation}\label{eq:shortu}
    U^{-1}(t+\delta t)\,e^{-i\epsilon\delta t}U(t) = 1+i\delta t\,U^{-1}(i\partial_t-\epsilon)U+O(\delta t^2)~.
\end{equation}
To first order in $\delta t$ the determinant involves only the sum of the diagonal elements over the occupied orbitals, i.e., the trace with $\hat f_0$. Writing the product over time slices as the phase $e^{iS[U]}$, we obtain the real-time action (see also Ref.~\cite{ref2})
\begin{equation}\label{eq:matrixS}
    S[U] = \int dt\,\Tr\!\left[\hat f_0\,U^{-1}(i\partial_t-\epsilon)U\right]~.
\end{equation}
In terms of the occupied orbitals $|u_i(t)\>=U(t)|i\>$ the same action reads
\begin{equation}\label{eq:berry-orbitals}
    S[U]=\int dt\,\sum_{i=1}^N\<u_i(t)|i\partial_t-\epsilon|u_i(t)\>~.
\end{equation}
The Wess-Zumino-Witten term is the sum of the Berry phases of the occupied orbitals, while the energy $\Tr(\hat f\epsilon)$ depends only on the occupied subspace. The measure and the time ordering are specified by Eqs.~\eqref{eq:time} and~\eqref{eq:link}.

For a time-dependent gauge transformation $V(t)$, let $W(t)$ be its restriction to the occupied reference subspace. Under $U\to UV$ the Slater determinant acquires the overall phase $e^{i\chi(t)}=\det W(t)$, so that the Berry term changes by a boundary term,
\begin{equation}\label{eq:berry-gauge}
    S[UV]-S[U] = \chi(0)-\chi(t_f)~.
\end{equation}
The phase of the thermal matrix element in Eq.~\eqref{eq:time} cancels the change in $e^{iS}$. For a closed path in the gauge group the action changes by an integer multiple of $2\pi$~\cite{wiegmann}.

\textit{Particle-hole excitations.} Let $g(\x)$ be a real spatial profile and $\delta(t)$ the Dirac delta function. A scalar potential $b\,g(\x)\delta(t)$ of integrated strength $b$ couples to the density integrated with weight $g$, denoted by $\mathcal O_g$. The corresponding change $\delta H(t)$ in the Hamiltonian is
\begin{equation}\label{eq:density-probe}
    \delta H(t)=b\,\delta(t)\mathcal{O}_g~, \qquad \mathcal{O}_g = \int d^dx\,g(\x)\psi^\dagger(\x)\psi(\x)~.
\end{equation}
Each orbital acquires the phase factor $e^{-ibg(\x)}$. With $\hat\x$ the position operator, let $\hat g=g(\hat\x)$. Labeling the orbitals by $r,s$, we obtain up to an overall phase
\begin{equation}\label{eq:micro-wave}
    e^{-ib\mathcal{O}_g}|GS\>\ \propto\
        |GS\>-ib\,\psi^\dagger_r\big[(1-\hat f_0)\hat g\hat f_0\big]_{rs}\psi_s|GS\>+O(b^2)~.
\end{equation}
The projectors restrict $s$ to occupied orbitals and $r$ to empty ones. A constant $g$ therefore gives only an overall phase. For $\hat\phi=-b\hat g$, Eq.~\eqref{eq:state} gives $\delta\hat f=-ib[\hat g,\hat f_0]+O(b^2)$.

\section{Fermi-surface waves in phase space}\label{sec:wave}

In the long-wavelength limit the particle-hole excitations in Eq.~\eqref{eq:micro-wave} describe deformations of the Fermi surface. For a translation-invariant system with dispersion $\epsilon(\p)$, the orbitals of Sec.~\ref{sec:micro} are plane waves in a periodic box with a large momentum cutoff. We take the thermodynamic limit at fixed density and remove the cutoff before using the continuum Weyl transform, keeping the momentum transfer $\q$ finite.

\subsection{From phase space to the Fermi surface}\label{sec:radial}

Write the two position arguments in Eq.~\eqref{eq:bilocal} as $\x+\y/2$ and $\x-\y/2$, with center $\x$ and separation $\y$. For mean momentum $\p$ and momentum transfer $\q$, the two plane waves have momenta $\p_\pm=\p\pm\q/2$ and relative phase
\begin{equation}\label{eq:wave-centre}
    \p_+\cdot(\x+\y/2)-\p_-\cdot(\x-\y/2) = \q\cdot\x+\p\cdot\y~.
\end{equation}
Thus $\x$ is conjugate to $\q$ and $\y$ to $\p$. Fourier transforming the kernel of $\hat\phi(t)$ in $\y$ gives its Weyl symbol $\phi(t,\x,\p)$,
\begin{equation}\label{eq:weyl}
    \phi(t,\x,\p) = \int d^dy\,e^{-i\p\cdot\y}
        \left\<\x+\frac{\y}{2}\right|\hat\phi(t)\left|\x-\frac{\y}{2}\right\>~.
\end{equation}
Let $\phi_\q(t,\p)$ be the coefficient of $e^{i\q\cdot\x}$ in $\phi(t,\x,\p)$. In the basis of plane waves normalized to unity in the box we obtain
\begin{equation}\label{eq:mid}
    \phi_\q(t,\p) = \left\<\p+\frac{\q}{2}\right|\hat\phi(t) \left|\p-\frac{\q}{2}\right\>~.
\end{equation}
Let $\psi_\p$ annihilate a fermion in the plane wave $|\p\>$. The distribution $f$ is the Weyl symbol of $\hat f$. In the Slater determinant $|\phi(t)\>$ its Fourier components are $f_\q(t,\p)=\<\psi^\dagger_{\p_-}\psi_{\p_+}\>$. Both relations are exact at arbitrary $q$.

Denote position and momentum gradients by $\partial_\x$ and $\partial_\p$, respectively. For two single-particle operators $\hat G$ and $\hat F$ with symbols $G$ and $F$, the symbol of their product is the Moyal product $G\star F$. With arrows indicating the direction of differentiation and $i$ summed from $1$ to $d$ we have
\begin{equation}\label{eq:star}
    \hat G\hat F \quad\longleftrightarrow\quad
        G\star F \equiv G\exp\!\left[\frac{i}{2}\left(
        \overleftarrow{\partial}_{x_i}\overrightarrow{\partial}_{p_i}
        -\overleftarrow{\partial}_{p_i}\overrightarrow{\partial}_{x_i}\right)\right]F~.
\end{equation}
The Weyl symbol of the commutator divided by $i$ is the Moyal bracket $\{\!\{G,F\}\!\}$,
\begin{equation}\label{eq:Moyal_bracket}
    \frac{1}{i}[\hat G,\,\hat F]\quad\longleftrightarrow\quad
        \{\!\{G,\,F\}\!\} \equiv \frac{1}{i}(G\star F-F\star G)~.
\end{equation}

We denote the symbols of $U=e^{i\hat\phi}$ and $U^{-1}$ by $u$ and $u^{-1}$, respectively. The Moyal exponential is defined by the series
\begin{equation}\label{eq:star-unitary}
    u = e_\star^{i\phi} = 1+i\phi-\frac{1}{2}\phi\star\phi+\cdots~, \qquad u^{-1} = e_\star^{-i\phi}~.
\end{equation}
Let $f_0$ denote the Weyl symbol of the ground-state projector $\hat f_0$. Equation~\eqref{eq:state} gives the distribution
\begin{equation}\label{eq:dist}
    f = u\star f_0\star u^{-1}~, \qquad f_0(\p) = \Theta(\mu-\epsilon(\p))~,
\end{equation}
which satisfies $f\star f=f$ since $u^{-1}\star u=1$. Temperature enters through the thermal matrix element in Eq.~\eqref{eq:time}.

The trace pairing $\<f,F\>$ in the phase-space representation is
\begin{equation}\label{eq:pairing}
    \<f,F\> \equiv \Tr(\hat f\hat F) = \int\frac{d^dx\,d^dp}{(2\pi)^d}\,f(\x,\p)F(\x,\p)~.
\end{equation}
Using the same notation for the single-particle Hamiltonian and its symbol $\epsilon(\p)$, we can thus write the action~\eqref{eq:matrixS} as
\begin{equation}\label{eq:phaseaction}
    S[\phi] = \int dt\int\frac{d^dx\,d^dp}{(2\pi)^d}\, f_0\star u^{-1}\star\big(i\partial_t u-\epsilon\star u\big)~.
\end{equation}
By cyclicity of the trace the energy term reduces to $-\int dt\,\<f,\epsilon\>$.

Let $\hat G$ be Hermitian and vanish at the endpoints. For the variation $\delta U=i\hat G U$ we have $\delta\hat f=i[\hat G,\hat f]$ and the variation of the Berry term is $-\int dt\,\Tr(\hat f\,\partial_t\hat G)$. Allowing for a perturbation $\delta\epsilon$ of the dispersion, we obtain the equation of motion in the two representations,
\begin{equation}\label{eq:moyal-kinetic}
    i\partial_t\hat f = [\epsilon+\delta\epsilon,\,\hat f]~, \qquad \partial_t f+\{\!\{f,\,\epsilon+\delta\epsilon\}\!\} = 0~.
\end{equation}

To leading order in gradients the Moyal bracket~\eqref{eq:Moyal_bracket} reduces to the canonical Poisson bracket
\begin{equation}\label{eq:canonical-poisson}
    \{G,\,F\} \equiv \partial_{x_i}G\,\partial_{p_i}F-\partial_{p_i}G\,\partial_{x_i}F~.
\end{equation}
Equation~\eqref{eq:moyal-kinetic} then reduces to the collisionless kinetic equation with corrections of third order in spatial derivatives.

\textit{The boundary of the Fermi sea.} Semiclassically, the gauge redundancy~\eqref{eq:right-gauge} follows from the invariance of $f_0$ under canonical transformations confined to the occupied or unoccupied region. A physical excitation requires a deformation of the boundary.

For a general Fermi surface in $d$ dimensions we use $\theta=(\theta_1,\ldots,\theta_{d-1})$ to label a point on the surface. The momentum vector $\p_F(\theta)$ at this point satisfies $\epsilon(\p_F(\theta))=\mu$. Let $\vect n$ be the outward unit normal and $\mathbf v_F=\partial_\p\epsilon|_{\p_F}=v_F\vect n$ the Fermi velocity, of magnitude $v_F>0$. We denote by $p_n$ the signed distance in momentum space from the surface, positive on the unoccupied side. In a neighborhood of the surface we write
\begin{equation}\label{eq:frame}
    \p = \p_F(\theta)+p_n\vect{n}(\theta)~.
\end{equation}
Expanding $\epsilon-\mu=v_Fp_n+O(p_n^2)$, we have
\begin{equation}\label{eq:radial-step}
    -\partial_\p f_0 = \mathbf{v}_F\,\delta(\epsilon-\mu) = \vect{n}\,\delta(p_n)~.
\end{equation}
Let $\partial_n$ denote the spatial derivative along $\vect n$. To first order in $\phi$ and to leading order in spatial derivatives, Eq.~\eqref{eq:dist} gives $\delta f=f-f_0=\{f_0,\phi\}=-\partial_\p f_0\cdot\partial_\x\phi$, or
\begin{equation}\label{eq:deltaf}
    \delta f = \delta(p_n)\,\partial_n\phi\big(t,\x,\p_F(\theta)\big)~, \qquad \partial_n = \vect{n}\cdot\partial_\x~.
\end{equation}
An outward displacement $\delta k_F$ along the local normal gives $\delta f=\delta(p_n)\delta k_F$. Comparing with Eq.~\eqref{eq:deltaf}, we identify the field of nonlinear bosonization with the restriction of the generator to the Fermi surface,
\begin{equation}\label{eq:restriction}
    \begin{split}
        \phi(t,\x,\theta) &\equiv \phi\big(t,\x,\p_F(\theta)\big)~, \\
        \delta k_F(t,\x,\theta) &= \partial_n\phi(t,\x,\theta)~.
    \end{split}
\end{equation}
Since $\partial_n$ acts in real space at fixed $\theta$, only the value of $\phi$ on the surface enters at this order. Writing the normal wave number as $q_n=\vect n\cdot\q$ and the boundary value as $\phi_\q(t,\theta)=\phi_\q(t,\p_F(\theta))$, we obtain the Fourier component of the displacement $\delta k_F(t,\q,\theta)=iq_n\phi_\q(t,\theta)$.

We extend $\theta_a$, $a=1,\ldots,d-1$, along the normals by taking it independent of $p_n$ in Eq.~\eqref{eq:frame}. Let $p_{F i}$ be the $i$th Cartesian component of $\p_F$. Using $\hat x_i=i\partial_{p_i}$ and differentiating $\theta_a(\p_F(\theta))=\theta_a$ along the surface gives
\begin{equation}\label{eq:mixed-local}
    \begin{split}
        {}[\hat x_i,\,\theta_a] &= i\,\partial_{p_i}\theta_a~, \qquad n_i\,\partial_{p_i}\theta_a = 0~, \\
        \frac{\partial p_{F i}}{\partial\theta_b}\,\left.\partial_{p_i}\theta_a\right|_{\p=\p_F(\theta)} &= \delta_{ab}~.
    \end{split}
\end{equation}
The longitudinal coordinate $x_n=\vect n\cdot\x$ thus commutes with every $\theta_a$, while the last relation identifies the conjugate transverse coordinates (Sec.~\ref{sec:higher}). For a circular Fermi surface $p_n=p-k_F$ and $\partial_\p\theta=\vect s_\theta/p$, see Fig.~\ref{fig:coordinates}. Thus $[\hat x_s,\theta]=i/k_F$ at $p=k_F$.

\begin{figure}[!t]
\centering
\includegraphics[width=.96\linewidth]{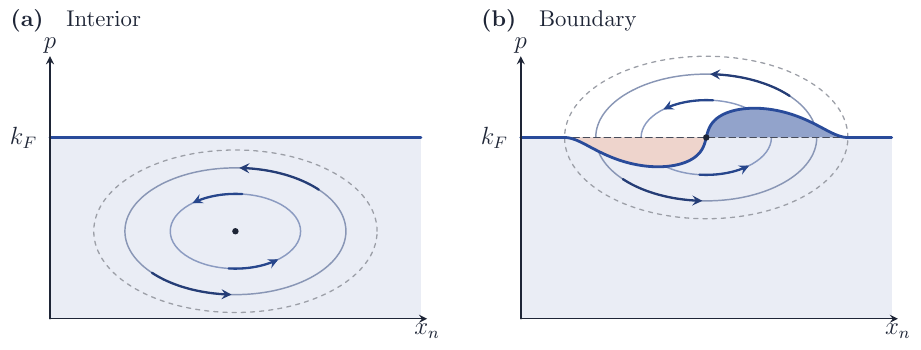}
\caption{An area-preserving flow in the $(x_n,p)$ plane. (a) A flow within the filled region leaves the Fermi sea unchanged. (b) A flow across the boundary $p=k_F$ (dashed line) produces a physical displacement. The pale red region is emptied and the dark blue region is filled. Their areas are equal.}
\label{fig:boundary}
\end{figure}

For a generator $\phi(x_n,p)$ the bracket $\{x_n,p\}=1$ gives the semiclassical shifts $\delta x_n$ and $\delta p$ of a fermion under an infinitesimal transformation $U=e^{i\hat\phi}$,
\begin{equation}\label{eq:boundary-flow}
    \delta x_n = -\partial_p\phi~, \qquad \delta p = \partial_n\phi~.
\end{equation}
This is an area-preserving flow in the $(x_n,p)$ plane, $\partial_n\delta x_n+\partial_p\delta p=0$. Conservation of the angle $\theta$ and the angular momentum $L_z=-p x_s$ fixes the transverse shift $\delta x_s=-x_s\,\delta p/p$. A flow confined to the interior leaves the Fermi sea unchanged. For a flow across the boundary the inward and outward displacements sweep out equal areas, see Fig.~\ref{fig:boundary}.

For a circular Fermi surface the displacement along $\vect n_\theta$ changes the local Fermi radius to $k_F+\delta k_F$. The distribution becomes
\begin{equation}\label{eq:wave-profile}
    f(t,\x,p\vect{n}_\theta) = \Theta\big(k_F+\delta k_F(t,\x,\theta)-p\big)~.
\end{equation}
Integrating the change over momentum gives the density variation $\delta\rho$ to linear order,
\begin{equation}\label{eq:height}
    \delta k_F = \partial_n\phi~, \qquad
        \delta\rho(t,\x) = k_F\int_0^{2\pi}\frac{d\theta}{(2\pi)^2}\,
        \delta k_F(t,\x,\theta)~.
\end{equation}

The integration constant $\lambda(t,x_s,\theta)$ in solving $\partial_n\phi=\delta k_F$ is arbitrary. Adding it to $\phi$ leaves $\delta k_F$ unchanged at this order. We return to this gauge freedom in Sec.~\ref{sec:mixed}.

For the scalar potential $b\,g(\x)\delta(t)$ in Eq.~\eqref{eq:density-probe}, each fermion receives a momentum transfer $-b\,\partial_\x g$, giving the initial condition
\begin{equation}\label{eq:initial-displacement}
    \phi(0,\x,\theta) = -bg(\x)~, \qquad \delta k_F(0,\x,\theta) = -b\,\partial_n g(\x)~.
\end{equation}

At finite $q$ consider two plane waves of momenta $\p_\pm=\p\pm\q/2$ and occupations $f_0(\p_\pm)$. For a function $G$ of momentum, $\Delta_\q G$ denotes its value at $\p_+$ minus its value at $\p_-$. By Eq.~\eqref{eq:mid}, the Fourier component $\delta f_\q$ of the change in the distribution is the matrix element of $\delta\hat f=i[\hat\phi,\hat f_0]$ between the two states,
\begin{equation}\label{eq:fermi-step}
    \Delta_\q G(\p)\equiv G(\p_+)-G(\p_-)~,\qquad
    \delta f_\q(\p)=-i\phi_\q(\p)\,\Delta_\q f_0(\p)~.
\end{equation}
If $\p_-$ is occupied and $\p_+$ is empty, $\Delta_\q f_0=-1$ and $\delta f_\q=i\phi_\q$. If both orbitals have the same occupation, $\delta f_\q=0$. Under integration against a smooth function of $\p$, $-\Delta_\q f_0$ reduces to $q_n\delta(p_n)$ to leading order by Eq.~\eqref{eq:radial-step}.

For a circular Fermi surface a displacement $\delta k_F$ changes the occupied area in an angular interval $d\theta$ by $k_F\delta k_F\,d\theta$ to first order. At finite $q$ we define the displacement by equating this area to the integral of $\delta f_\q$ over the same interval,
\begin{equation}\label{eq:radial-moment}
    \delta k_F(\q,\theta) = \frac{1}{k_F}\int_0^\infty p\,dp\,\delta f_\q(p\vect{n}_\theta)~.
\end{equation}
This gives Eq.~\eqref{eq:restriction} at long wavelengths. The momentum derivatives in Eq.~\eqref{eq:star} act before the radial integration.

\subsection{Action of a Fermi-surface wave}

For a general Fermi surface, integration along the normal gives
\begin{equation*}
    \int dp_n\,\delta f(t,\x,\p)=\delta k_F(t,\x,\theta)
\end{equation*}
to the order of Eq.~\eqref{eq:deltaf}. Denote the surface area element by $d^{d-1}p_F$, equal to $k_F\,d\theta$ for a circle. Since $v_F\delta(\epsilon-\mu)=\delta(p_n)$, for smooth $F$ we have
\begin{equation}\label{eq:normal-integration}
    \int d^dp\,v_F\delta(\epsilon-\mu)\,F(\p) = \int d^{d-1}p_F\,F\big(\p_F(\theta)\big)~.
\end{equation}
Integrating over the displaced layer with weights $1$ and $\epsilon-\mu\simeq v_Fp_n$ gives the changes in the density and in the energy measured relative to the chemical potential,
\begin{equation}\label{eq:surface-energy}
    \begin{split}
        \delta\rho(t,\x) &= \int\frac{d^{d-1}p_F}{(2\pi)^d}\,\delta k_F~, \\[4pt]
        \delta\<H-\mu N\> &= \frac{1}{2}\int d^dx\int\frac{d^{d-1}p_F}{(2\pi)^d}\, v_F\,(\delta k_F)^2~.
    \end{split}
\end{equation}
For periodic $\phi$ the total particle number is unchanged, while the energy cost is the same for inward and outward displacements.

We now expand the action~\eqref{eq:matrixS} about the ground state, denoting the term of order $m$ in $\phi$ by $S^{(m)}$. With $\partial_t$ acting on $U$ and $[i\partial_t-\epsilon,\hat\phi]=i\partial_t\hat\phi-[\epsilon,\hat\phi]$, we have
\begin{equation}\label{eq:expand}
    \begin{split}
        U^{-1}(i\partial_t-\epsilon)U &= -\epsilon+i[i\partial_t-\epsilon,\,\hat\phi] +\frac{1}{2}[\hat\phi,\,[i\partial_t-\epsilon,\,\hat\phi]]+\cdots~.
    \end{split}
\end{equation}
The linear term in the action vanishes since $[\epsilon,\hat f_0]=0$ and the fluctuations vanish at the endpoints. To quadratic order, using cyclicity of the trace, we obtain
\begin{equation}\label{eq:quadratic}
    S^{(2)} = \frac{1}{2}\int dt\,\Tr\!\left( [\hat f_0,\,\hat\phi]\,[i\partial_t-\epsilon,\,\hat\phi]\right)~.
\end{equation}
For $\p_-$ occupied and $\p_+$ empty, the particle-hole energy is $\Delta_\q\epsilon(\p)$. Combining the two conjugate matrix elements of $\hat\phi$ and integrating by parts, we obtain
\begin{equation}\label{eq:orbital-action}
    \int dt\,\phi_\q^*(\p) \big[i\partial_t-\Delta_\q\epsilon(\p)\big]\phi_\q(\p)~.
\end{equation}

Thus each particle-hole pair appears once. In the long-wavelength limit the two commutators in Eq.~\eqref{eq:quadratic} have symbols $iv_F\delta(\epsilon-\mu)\,\partial_n\phi$ and $i(\partial_t+v_F\partial_n)\phi$, respectively, with the first restricting the trace to the Fermi surface. Defining the quadratic Lagrangian $L^{(2)}$ by $S^{(2)}=\int dt\,L^{(2)}$, we find from Eqs.~\eqref{eq:pairing} and~\eqref{eq:normal-integration}
\begin{equation}\label{eq:surface-L}
    L^{(2)} = -\frac{1}{2}\int d^dx\int\frac{d^{d-1}p_F}{(2\pi)^d}\, \partial_n\phi\,(\partial_t+v_F\partial_n)\phi~.
\end{equation}
The second term reproduces the energy in Eq.~\eqref{eq:surface-energy} with a minus sign. To cubic order we find
\begin{equation}\label{eq:cubic}
    S^{(3)} = -\frac{i}{6}\int dt\,\Tr\!\left(
        [\hat f_0,\,\hat\phi]\,[\hat\phi,\,[i\partial_t-\epsilon,\,\hat\phi]]\right)~.
\end{equation}

While $[\hat f_0,\hat\phi]$ selects transitions across the Fermi surface, the nested commutator involves momentum derivatives of $\phi$ itself and must be evaluated before restricting $\phi$ to the surface (Sec.~\ref{sec:rotor}).

\subsection{Equation of motion}

Let $\delta\epsilon(t,\x,\theta)$ be the change in the dispersion evaluated on the equilibrium Fermi surface. Its contribution $\delta H$ to the energy, to first order in $\phi$, is
\begin{equation}\label{eq:linear-coupling}
    \delta H = \int d^dx\int\frac{d^{d-1}p_F}{(2\pi)^d}\, \delta\epsilon(t,\x,\theta)\,\partial_n\phi(t,\x,\theta)~.
\end{equation}
Varying $S^{(2)}-\int dt\,\delta H$ with respect to $\phi$ we obtain
\begin{equation}\label{eq:transport}
    (\partial_t+v_F\partial_n)\delta k_F = -\partial_n\delta\epsilon~.
\end{equation}
In the absence of the perturbation each element of the Fermi surface propagates with its own Fermi velocity, preserving the transverse profile of the wave,
\begin{equation}\label{eq:prop}
    \delta k_F(t,\x,\theta) = \delta k_F\big(0,\x-\mathbf{v}_F(\theta)t,\theta\big)~.
\end{equation}

For a circular Fermi surface we take $x_n=0$ as the origin on each line of motion. To recover $\phi$ we integrate Eq.~\eqref{eq:height} at fixed $t$, $x_s$ and $\theta$,
\begin{equation}\label{eq:inverse-wave}
    \phi(t,x_n,x_s,\theta)-\phi(t,0,x_s,\theta) = \int_0^{x_n}dx'_n\,\delta k_F(t,x'_n,x_s,\theta)~.
\end{equation}
The displacement leaves one integration constant $\phi(t,0,x_s,\theta)$ undetermined on each oriented line. This is the residual gauge freedom of the boundary field. For periodic $\phi$ the integral of $\delta k_F$ over a period vanishes.

\textit{The Schwinger term.} The relation between $\delta k_F$ and $\phi$ also follows from the algebra of one-body operators. For any two single-particle operators $\hat G$ and $\hat F$ the fermion anticommutators imply $[\mathcal O_G,\mathcal O_F]=\mathcal O_{[\hat G,\hat F]}$. We denote normal ordering with respect to $|GS\>$ by colons, so that $\mathopen{:}\mathcal O_G\mathclose{:}=\mathcal O_G-\Tr(\hat f_0\hat G)$. The commutator then reads
\begin{equation}\label{eq:schwinger}
    [{:}\mathcal{O}_G{:},\,{:}\mathcal{O}_F{:}]
        = [\hat G,\,\hat F]_{ab}\,{:}\psi_a^\dagger\psi_b{:}
        +\Tr\big(\hat f_0[\hat G,\,\hat F]\big)~.
\end{equation}
The last term, the Schwinger term, vanishes whenever either operator commutes with $\hat f_0$. For operators $\hat F$ and $\hat G$ transferring momenta $\q$ and $-\q$, respectively, with matrix elements $F_\q(\p)$ and $G_{-\q}(\p)$ defined as in Eq.~\eqref{eq:mid}, we find
\begin{equation}\label{eq:schwinger-momentum}
    \Tr\big(\hat f_0[\hat G,\,\hat F]\big) = -\sum_\p G_{-\q}(\p)F_\q(\p)\,\Delta_\q f_0(\p)~.
\end{equation}
For ordinary densities the sum vanishes by a shift of momentum, provided all occupied momenta and their translates lie below the cutoff. Let $G$ and $F$ be the Weyl symbols of $\hat G$ and $\hat F$. For smooth form factors held fixed as $q\to0$ we find from Eqs.~\eqref{eq:radial-step} and~\eqref{eq:normal-integration}
\begin{equation}\label{eq:schwinger-surface}
    i\Tr\big(\hat f_0[\hat G,\,\hat F]\big) = \int d^dx\int\frac{d^{d-1}p_F}{(2\pi)^d}\, G\,\partial_n F+O(q^3)~.
\end{equation}
For $F=\phi$ this is the linear change of $\<\mathcal O_G\>$ and reproduces $\delta k_F=\partial_n\phi$.

\subsection{Surface waves in a magnetic field}\label{sec:wave-berry}

In a uniform magnetic field $B$ perpendicular to the plane the straight lines of motion become cyclotron orbits. We derive the relation between the derivative of $\phi$ along an orbit and the displacement of the Fermi surface (see also Ref.~\cite{yewang}).

Consider a fermion of charge $-1$ in an isolated Bloch band in $d$ dimensions. Let $\p$ be its kinetic momentum, $\epsilon(\p)$ the band energy and $|w_\p\>$ the periodic part of the Bloch wave. Let $\vect A(\x)$ be the electromagnetic vector potential associated with local $U(1)$ phase transformations of the fermion. In momentum space the Bloch states define the Berry connection $\bm{\mathcal A}(\p)$ with components $\mathcal A_i(\p)=i\<w_\p|\partial_{p_i}w_\p\>$. A dot denotes a time derivative. In a weak static field the semiclassical action $S$ of a single wave packet is~\cite{sun,xiao}
\begin{equation}\label{eq:band-oneform}
    S = \int dt\,\Big[(\p-\vect{A}(\x))\cdot\dot\x +\bm{\mathcal{A}}(\p)\cdot\dot\p-\epsilon(\p)\Big]~.
\end{equation}
Let $\Lambda(\x)$ and $\xi(\p)$ be real gauge parameters in position and momentum space, respectively. Under the electromagnetic gauge transformation $\vect A\to\vect A+\partial_\x\Lambda$ the Lagrangian changes by $-d\Lambda/dt$. Rephasing the Bloch functions by $|w_\p\>\to e^{i\xi}|w_\p\>$ shifts the Berry connection by $-\partial_\p\xi$ and the Lagrangian by $-d\xi/dt$. The freedom to choose a basis for the occupied subspace in Eq.~\eqref{eq:right-gauge} remains even after both phase conventions have been fixed.

Let $\mathsf X=(\x,\p)$ denote the phase-space coordinates and $\partial_I=\partial/\partial\mathsf X^I$, with $I,J=1,\ldots,2d$ and $i,j=1,\ldots,d$. Varying the action gives the equations of motion in terms of the symplectic form $\varpi$,
\begin{equation}\label{eq:phase-curl}
    \varpi_{IJ}\dot{\mathsf X}^J = \partial_I\epsilon~, \qquad
    \varpi=\begin{pmatrix}
        \partial_{x_j}A_i-\partial_{x_i}A_j & -\delta_{ij} \\
        \delta_{ij} & \partial_{p_i}\mathcal A_j-\partial_{p_j}\mathcal A_i
    \end{pmatrix}~.
\end{equation}
The inverse of $\varpi$ gives the Poisson bracket of two functions $G$ and $F$ on phase space,
\begin{equation}\label{eq:phase-bracket}
    \{G,\,F\} = \partial_I G\,(\varpi^{-1})^{IJ}\partial_J F~.
\end{equation}
The factor $\sqrt{\det\varpi}$ gives the phase-space volume relative to the canonical measure. For a single-particle operator $\hat F$ with symbol $F$, the semiclassical trace is
\begin{equation*}
    \Tr\hat F=\int\frac{d^dx\,d^dp}{(2\pi)^d}\,\sqrt{\det\varpi}\,F(\x,\p)~.
\end{equation*}

In two dimensions $B=\partial_{x_1}A_2-\partial_{x_2}A_1$ and the Berry curvature is $\Omega=\partial_{p_1}\mathcal A_2-\partial_{p_2}\mathcal A_1$. We take $1+B\Omega>0$ and use the antisymmetric tensor $\vareps_{ij}$ with $\vareps_{12}=1$. Equation~\eqref{eq:phase-curl} gives $\sqrt{\det\varpi}=1+B\Omega$ and
\begin{equation}\label{eq:band-brackets}
    \{x_i,\,x_j\} = \frac{\Omega\vareps_{ij}}{1+B\Omega}~, \qquad
        \{x_i,\,p_j\} = \frac{\delta_{ij}}{1+B\Omega}~, \qquad
        \{p_i,\,p_j\} = -\frac{B\vareps_{ij}}{1+B\Omega}~.
\end{equation}

\textit{Displacement of the Fermi surface.} Take $B$ uniform and both the dispersion and the Berry curvature isotropic. In terms of the zero-field dispersion $\epsilon_0$ and the orbital magnetic moment $\mathfrak m$, the energy to first order in $B$ is $\epsilon(p)=\epsilon_0(p)-B\mathfrak m(p)$. We define $k_F$ by $\epsilon(k_F)=\mu$ and take $v_F=\epsilon'(k_F)>0$. Since $\{f_0,\phi\}=\delta(p-k_F)\{\phi,p\}$, Eqs.~\eqref{eq:wave-profile} and~\eqref{eq:band-brackets} give, with $\partial_\theta$ taken at fixed $\x$, 
\begin{equation}\label{eq:magnetic-height}
    \delta k_F = \frac{1}{1+B\Omega(k_F)}\left(\partial_n+\frac{B}{k_F}\partial_\theta\right)\phi~.
\end{equation}
At $B=0$ we recover $\delta k_F=\partial_n\phi$ for arbitrary Berry curvature. The bracket $\{x_i,x_j\}$ drops out for uniform $f_0$ but can contribute for two spatially varying perturbations~\cite{prs}. On the Fermi surface $\dot\x=\frac{v_F\vect n_\theta}{1+B\Omega(k_F)}$ and $\dot\theta=\frac{Bv_F}{k_F[1+B\Omega(k_F)]}$. Hence
\begin{equation}\label{eq:along-orbit}
    v_F\,\delta k_F = \{\phi,\,\epsilon\}\big|_{p=k_F} = \dot\x\cdot\partial_\x\phi+\dot\theta\,\partial_\theta\phi~.
\end{equation}
Thus $v_F\delta k_F$ is the derivative of $\phi$ along the unperturbed orbit at fixed observation time. For single-valued $\phi$ its integral over a cyclotron period vanishes, leaving one undetermined constant per orbit.

\textit{Berry phase of the wave.} Let $L_{\rm B}^{(2)}$ denote the part of the quadratic Lagrangian containing the time derivative. Expanding $iU^{-1}\partial_tU$ in Eq.~\eqref{eq:matrixS} gives
\begin{equation}\label{eq:wave-berry-term}
    \begin{split}
        L_{\rm B}^{(2)} &= \frac{1}{2}\int\frac{d^2x\,d^2p}{(2\pi)^2}\,(1+B\Omega)\, f_0\,\{\partial_t\phi,\,\phi\} \\[3pt]
        &= -\frac{1}{2}\int\frac{d^2x\,d^2p}{(2\pi)^2}\,(1+B\Omega)\,\partial_t\phi\,\{f_0,\,\phi\} \\[3pt]
        &= -\frac{1}{2}\int\frac{d^2x\,d\theta}{(2\pi)^2}\, \partial_t\phi\left(k_F\partial_n\phi+B\partial_\theta\phi\right)~.
    \end{split}
\end{equation}
In the second line we integrated by parts. In the last line we used $\{f_0,\phi\}=\delta(p-k_F)\delta k_F$ and Eq.~\eqref{eq:magnetic-height}. The factor $1+B\Omega(k_F)$ in the measure cancels the denominator in $\delta k_F$. Including the energy and the perturbation $\delta\epsilon$, we find
\begin{equation}\label{eq:magnetic-action}
    L^{(2)} = -\frac{k_F}{2}\int\frac{d^2x\,d\theta}{(2\pi)^2}\,[1+B\Omega(k_F)]\,
        \delta k_F\big(\partial_t\phi+v_F\,\delta k_F+2\delta\epsilon\big)~.
\end{equation}
In the first term the variations of $\delta k_F$ and $\partial_t\phi$ contribute equally, giving
\begin{equation}\label{eq:magnetic-wave}
    [1+B\Omega(k_F)]\,\partial_t\delta k_F
        = -\left(\partial_n+\frac{B}{k_F}\partial_\theta\right)
        \big(v_F\,\delta k_F+\delta\epsilon\big)~.
\end{equation}
We have neglected quantum oscillations of the equilibrium distribution.

\textit{The space of orbits.} For $B\ne0$ the guiding center $\R=(R_1,R_2)$ is the center of the circular orbit in real space,
\begin{equation}\label{eq:orbit-center}
    R_i = x_i-\frac{\vareps_{ij}p_j}{B}~.
\end{equation}
Using Eq.~\eqref{eq:band-brackets} we find
\begin{equation}\label{eq:center-bracket}
    \{R_i,\,p_j\} = 0~, \qquad \{R_1,\,R_2\} = \frac{1}{B}~.
\end{equation}
The freedom to add a constant on each orbit is therefore parametrized by a function of $\R$. Such a function generates an APD of the guiding-center plane with oriented area element $B\,dR_1\,dR_2$.

To take the limit $B\to0$ we write $\R=(k_F/B+x_s)\vect s_\theta$ at the point $x_n=0$ on a local arc of the orbit. Changing variables in Eq.~\eqref{eq:center-bracket} gives
\begin{equation}\label{eq:orbit-area}
    B\,dR_1\,dR_2 = (k_F+B x_s)\,dx_s\,d\theta \ \longrightarrow\ k_F\,dx_s\,d\theta~.
\end{equation}
Equivalently, $\{x_s,\theta\}=1/(k_F+B x_s)$. As the cyclotron radius $k_F/|B|$ diverges at fixed $x_s$, the arc approaches an oriented straight line. The guiding center recedes to infinity while the bracket of the offset and direction of the line tends to $1/k_F$.

\section{Mixed noncommutativity and APD gauge symmetry}\label{sec:mixed}

The gauge symmetry of interest here is the freedom to choose the occupied orbitals at fixed electromagnetic potential and fixed Bloch basis, Eq.~\eqref{eq:right-gauge}. We return to a circular Fermi surface at zero field and with vanishing Berry curvature.

Let $\lambda(t,\x,\p)$ be the Weyl symbol of the generator $\hat\lambda$ of Eq.~\eqref{eq:gauge-physical}. The canonical transformation it generates leaves $f_0$ invariant if the flow is tangent to the Fermi surface, see Fig.~\ref{fig:boundary}(a). Since $\{f_0,\lambda\}=\delta(\mu-\epsilon)\{\lambda,\epsilon\}$, the condition at the boundary is
\begin{equation}\label{eq:orbit-gauge}
    \{\lambda,\,\epsilon\}\big|_{p=k_F} = 0~.
\end{equation}
By Eq.~\eqref{eq:along-orbit} this says that $\lambda$ is constant along each unperturbed orbit at fixed time. On the Fermi surface at zero field, $\partial_n\lambda=0$, so $\lambda$ depends only on $t,x_s$ and $\theta$. At linear order the corresponding right multiplication $U\to Ue^{-i\hat\lambda}$ shifts the boundary field by the integration constant of Eq.~\eqref{eq:inverse-wave},
\begin{equation}\label{eq:wave-shift}
    \phi(t,x_n,x_s,\theta)\ \longrightarrow\ \phi(t,x_n,x_s,\theta)-\lambda(t,x_s,\theta)~.
\end{equation}
The energy of the wave is unchanged. The change of the Berry term in Eq.~\eqref{eq:wave-berry-term} is proportional to the integral of $\partial_n(\phi\,\partial_t\lambda)$ and vanishes for periodic fields or in the absence of a boundary term.

In the absence of a perturbation, Eq.~\eqref{eq:transport} gives $\partial_n(\partial_t+v_F\partial_n)\phi=0$. We can thus choose $\partial_t\lambda$ in Eq.~\eqref{eq:wave-shift} so that $(\partial_t+v_F\partial_n)\phi=0$. To extend the gauge transformation beyond linear order we need the algebra of functions of $x_s$ and $\theta$.

\subsection{Transverse position and mixed commutation relations}

The Moyal bracket of $x_i$ with a function $F(\p)$ is exact at first order in derivatives. By Eq.~\eqref{eq:star},
\begin{equation}\label{eq:linear-moyal}
    \{\!\{x_i,\,F(\p)\}\!\} = \partial_{p_i}F = (n_\theta)_i\partial_p F+\frac{1}{p}(s_\theta)_i\partial_\theta F~.
\end{equation}
The components conjugate to $dp$ and $p\,d\theta$ are $x_n$ and $x_s$, respectively, see Fig.~\ref{fig:coordinates}(b). Since $\vect n_\theta$ and $\vect s_\theta$ depend on momentum, projecting the position operator $\hat x_i=i\partial_{p_i}$ onto these two directions requires symmetrization. With the integration measure $p\,dp\,d\theta$ we obtain
\begin{equation}\label{eq:ops}
    \begin{split}
        \hat x_n &= \frac{1}{2}\big[(n_\theta)_i\hat x_i+\hat x_i(n_\theta)_i\big]
            = i\left(\partial_p+\frac{1}{2p}\right)~, \\[3pt]
        \hat x_s &= \frac{1}{2}\big[(s_\theta)_i\hat x_i+\hat x_i(s_\theta)_i\big] = \frac{i}{p}\partial_\theta~.
    \end{split}
\end{equation}

Acting on smooth wave functions supported away from $p=0$ and the cut in $\theta$, we thus have
\begin{equation}\label{eq:projected-mixed}
    \begin{aligned}
        {}[\hat x_n,\,p] &= i~, & [\hat x_n,\,\theta] &= 0~, \\[3pt]
        {}[\hat x_s,\,p] &= 0~, & [\hat x_s,\,\theta] &= \frac{i}{p}~.
    \end{aligned}
\end{equation}
Differentiating the factor $1/p$ in $\hat x_s$ before restricting to the Fermi surface, we obtain the nonvanishing commutator of the two projections of the position operator,
\begin{equation}\label{eq:projected-position}
    [\hat x_n,\,\hat x_s] = -\frac{i}{p}\hat x_s~, \qquad [\hat x_n,\,p\hat x_s] = 0~.
\end{equation}

The second relation expresses conservation of angular momentum under radial translations. Using $L_z=x_1p_2-x_2p_1=-p x_s$ and $dx_n=\vect n_\theta\cdot d\x+x_s\,d\theta$ we obtain
\begin{equation}\label{eq:oneform}
    \p\cdot d\x = p\,dx_n+L_z\,d\theta~.
\end{equation}
Thus the two canonical pairs are $(x_n,p)$ and $(\theta,L_z)$. In operator language,
\begin{equation}\label{eq:mixed}
    [\hat x_n,\,p] = i~, \qquad [\theta,\,L_z] = i~, \qquad [\hat x_n,\,L_z] = 0~.
\end{equation}
A canonical transformation in the $(x_n,p)$ plane can move the boundary of the Fermi sea, see Fig.~\ref{fig:boundary}(b). Restricted to $p=k_F$, the first term in Eq.~\eqref{eq:oneform} is a total derivative, while the second, $-k_F x_s\,d\theta$, defines the symplectic structure on the space of oriented lines. We refer to this space as the transverse phase space. Correspondingly, the phase space measure factorizes as
\begin{equation}\label{eq:apd-measure}
    \frac{d^2x\,d^2p}{(2\pi)^2} = \frac{dx_n\,dp}{2\pi}\,\frac{p\,dx_s\,d\theta}{2\pi}~.
\end{equation}
At $p=k_F$ the area $k_F\,dx_s\,d\theta$ is the change in the relative phase of two plane waves separated by $d\theta$ under a transverse displacement $dx_s$. While Eq.~\eqref{eq:projected-mixed} holds locally in $\theta$, for periodic functions we have the global relations
\begin{equation}\label{eq:periodic}
    [\hat x_s,\,F(\theta)] = \frac{i}{k_F}\partial_\theta F~, \qquad
        [\hat x_s,\,e^{i\ell\theta}] = -\frac{\ell}{k_F}e^{i\ell\theta}~.
\end{equation}
For any integer $m$, the angular harmonic $e^{im\theta}$ is an eigenfunction of $\hat x_s$ with eigenvalue $-m/k_F$. Multiplication by $e^{i\ell\theta}$ therefore translates a wave packet by $-\ell/k_F$. The spacing $1/k_F$ gives one state per area $2\pi/k_F$ in $(x_s,\theta)$.

Equation~\eqref{eq:periodic} is the guiding-center algebra of a Landau level on a cylinder~\cite{cylinder}, with the area element obtained in the zero-field limit of Eq.~\eqref{eq:orbit-area}. This correspondence concerns the algebra at fixed $p=k_F$ and implies no cyclotron gap.

\subsection{Area-preserving diffeomorphisms as a gauge symmetry}\label{sec:apd}

\textit{Gauge redundancy.} Let $\hat\lambda$ be a Hermitian operator built from $L_z$ and periodic functions of $\theta$. For $V=e^{-i\hat\lambda}$, Eq.~\eqref{eq:mixed} gives $[V,p]=0$. Since $\hat f_0=\Theta(k_F-p)$, the transformation $U\to UV$ leaves the distribution invariant at any amplitude,
\begin{equation}\label{eq:rotated-radius}
    (UV)\hat f_0(UV)^{-1}=U\hat f_0U^{-1}=\Theta(k_F-UpU^{-1})~.
\end{equation}
The endpoint phases in Eq.~\eqref{eq:berry-gauge} cancel in the trace.

The full gauge group in Eq.~\eqref{eq:right-gauge} also includes transformations mixing orbitals of equal occupation at different energies. For $\p_\pm=\p\pm\q/2$ the Fourier component $\lambda_\q(\p)=\<\p_+|\hat\lambda|\p_-\>$ of the generator transfers momentum $\q$ [Eq.~\eqref{eq:mid}]. Since $\hat f_0$ is diagonal in momentum, $[\hat f_0,\hat\lambda]=0$ gives
\begin{equation}\label{eq:stabwave}
    0=\<\p_+|[\hat f_0,\hat\lambda]|\p_-\>
      =\big[f_0(\p_+)-f_0(\p_-)\big]\,\lambda_\q(\p)~.
\end{equation}
The factor in brackets is the occupation difference $\Delta_\q f_0(\p)$ of Eq.~\eqref{eq:fermi-step}. If $\p_-$ is occupied and $\p_+$ empty, it is $-1$. A nonzero $\phi_\q(\p)$ then creates a particle-hole pair, whereas $\lambda_\q(\p)$ must vanish. For equal occupations $\lambda_\q(\p)$ is unrestricted.

In terms of Weyl symbols, $\{\!\{f_0,\lambda\}\!\}=0$ reduces at leading order to $\delta(p-k_F)\partial_n\lambda=0$. At fixed time the boundary value of $\lambda$ depends only on $x_s$ and $\theta$. We choose an extension $\lambda_{\rm ext}$ off the surface that is constant at fixed $L_z=-p x_s$ and $\theta$, namely $\lambda_{\rm ext}(p,x_s,\theta)=\lambda(-L_z/k_F,\theta)$. In the coordinates $(p,x_n,x_s,\theta)$ each partial derivative holds the other three coordinates fixed. This extension leaves $x_n$ unchanged,
\begin{equation}\label{eq:apd-extension}
    \{x_n,\,\lambda_{\rm ext}\} = \left(\partial_p-\frac{x_s}{p}\partial_s\right)\lambda(p x_s/k_F,\theta) = 0~.
\end{equation}
The two terms combine to give a derivative at fixed $L_z$. The second term comes from the commutator of the two components of position in Eq.~\eqref{eq:projected-position}.

\textit{Area-preserving diffeomorphisms.} Consider a wave packet centered at $(x_s,\theta)$ on the surface $p=k_F$. Under $V=e^{-i\hat\lambda}$ the expectation value of an observable $\hat G$ changes by the expectation value of $i[\hat\lambda,\hat G]$ to first order. Since $[\hat x_s,\theta]=i/k_F$, the semiclassical displacements $\delta x_s$ and $\delta\theta$ of the center are
\begin{equation}\label{eq:gauge-apd}
    \delta x_s = \frac{1}{k_F}\partial_\theta\lambda~, \qquad \delta\theta = -\frac{1}{k_F}\partial_s\lambda~.
\end{equation}
In particular, varying $\theta$ at fixed $x_n$ and $x_s$ changes the directions of $\x$ and $\p$ by the same angle. The relation to the angular derivative at fixed $\x$ used in Eq.~\eqref{eq:magnetic-height} is
\begin{equation}\label{eq:rotation}
    \left.\partial_\theta\right|_{x_n,x_s} = \left.\partial_\theta\right|_{\x}+x_n\partial_s-x_s\partial_n~.
\end{equation}
The divergence of the displacement in Eq.~\eqref{eq:gauge-apd} vanishes,
\begin{equation}\label{eq:apd-constraint}
    \partial_s\delta x_s+\partial_\theta\delta\theta = 0~.
\end{equation}
Hence the flow preserves $k_F\,dx_s\,d\theta$. Conversely, every local solution of Eq.~\eqref{eq:apd-constraint} has the form~\eqref{eq:gauge-apd}. The generator $\lambda$ is the integration constant in Eq.~\eqref{eq:inverse-wave}. Right multiplication $U\to UV$ therefore realizes the APDs as a gauge symmetry of the semiclassical action.

Now let $F(x_s,\theta)$ be a scalar transported by this flow. At a fixed point its change $\delta_\lambda F$ is obtained by following the flow backwards, $\delta_\lambda F=-\delta x_s\,\partial_s F-\delta\theta\,\partial_\theta F$. Thus
\begin{equation}\label{eq:apd-bracket}
    \delta_\lambda F = \{\lambda,\,F\} =
        \frac{1}{k_F}\left(\partial_s\lambda\,\partial_\theta F-\partial_\theta\lambda\,\partial_s F\right)~.
\end{equation}
For two generators $\lambda_1$ and $\lambda_2$, the Jacobi identity gives the commutator of the transformations acting on $F$,
\begin{equation}\label{eq:apd-algebra}
    [\delta_{\lambda_1},\,\delta_{\lambda_2}]F = \{\{\lambda_1,\,\lambda_2\},\,F\}~.
\end{equation}
Here we restrict ourselves to single-valued generators periodic in $\theta$. APDs have also been considered in the theories of vortex lattices~\cite{tkachenko,vortex} and fractional quantum Hall states~\cite{ncfqh,graviton} (see Refs.~\cite{vpd,lifshitz} for volume-preserving diffeomorphisms in three dimensions).

The transformation of $\phi$ under right multiplication of $U$ follows by expanding $e^{i\hat\phi}e^{-i\hat\lambda}$ to first order in $\hat\lambda$,
\begin{equation}\label{eq:nonlinear-wave-gauge}
    \phi\ \longrightarrow\ \phi-\lambda-\frac{1}{2}\{\!\{\lambda,\,\phi\}\!\}+O(\lambda\phi^2)~.
\end{equation}
The Moyal bracket acts on the full Weyl symbols in $(\x,\p)$. The term $-\lambda$ shifts the integration constant in Eq.~\eqref{eq:inverse-wave}. To see why the second term is needed, let $f^{(1)}$ be the change in $f$ linear in $\phi$ and expand the distribution~\eqref{eq:dist} to quadratic order,
\begin{equation}\label{eq:distribution-expansion}
    f=f_0+f^{(1)}+\frac12\{\!\{f^{(1)},\phi\}\!\}+O(\phi^3)~,
    \qquad f^{(1)}=\{\!\{f_0,\phi\}\!\}~.
\end{equation}
Since $\{\!\{f_0,\lambda\}\!\}=0$, the Jacobi identity gives $\delta f^{(1)}=-\frac12\{\!\{\lambda,f^{(1)}\}\!\}$ at order $\lambda\phi$. The shift $\phi\to\phi-\lambda$ in the quadratic term cancels this change. Thus $\phi$ can change on the Fermi surface while $f$ stays fixed.

\textit{Action on a Fermi-surface wave.} Let $U$ excite the wave. Applying $V$ before or after $U$ gives, respectively,
\begin{equation}\label{eq:apd-two-actions}
    \begin{split}
        (UV)\hat f_0(UV)^{-1} &= \hat f~, \\
        (VU)\hat f_0(VU)^{-1} &= V\hat f V^{-1}~.
    \end{split}
\end{equation}
In the first line $V$ acts on the reference state and amounts to a gauge transformation. In the second line it acts on the wave. A displacement tangent to the equilibrium Fermi surface can have a normal component on the deformed surface.

To linear order in the wave, $f=f_0+\delta(p-k_F)\delta k_F$. Since $\{\lambda,p\}=0$, the derivative in $\{\lambda,f\}$ acts only on $\delta k_F$. With the extension~\eqref{eq:apd-extension}, $x_n$ is fixed and the second line of Eq.~\eqref{eq:apd-two-actions} involves only the transverse bracket~\eqref{eq:apd-bracket}. For an infinitesimal APD we find
\begin{equation}\label{eq:wave-apd}
    \delta k_F\ \longrightarrow\ \delta k_F+\{\lambda,\,\delta k_F\}~.
\end{equation}
For a generator $\lambda=a\cos(\ell\theta)$ of amplitude $a$, the angle is unchanged and the transverse shift is $-\frac{a\ell}{k_F}\sin(\ell\theta)$. The profile becomes
\begin{equation}\label{eq:apd-packet}
    \delta k_F(x_n,x_s,\theta)\ \longrightarrow\
        \delta k_F\!\left(x_n,x_s+\frac{a\ell}{k_F}\sin(\ell\theta),\theta\right)~.
\end{equation}

\subsection{Quantum effects and transverse translations}\label{sec:rotor}

Consider a transverse Fourier mode $e^{ikx_s}$ of wave number $k$. To first order in $a$ the translation in Eq.~\eqref{eq:apd-packet} acts by a derivative $\partial_s$, giving a factor $ik$. For the quantum theory we use Eq.~\eqref{eq:periodic} at $p=k_F$,
\begin{equation}\label{eq:angular-matrix}
    e^{ik\hat x_s}e^{i\ell\theta}=e^{-i\ell k/k_F}e^{i\ell\theta}e^{ik\hat x_s}~.
\end{equation}
More generally, consider two Fourier components of the APD generators with integer angular momenta $\ell,\ell'$ and transverse wave numbers $k,k'$. Denote the first component by $\lambda_{\ell,k}$ and its Weyl-ordered operator by $\hat\lambda_{\ell,k}$,
\begin{equation}\label{eq:rotor}
    \lambda_{\ell,k} = e^{i\ell\theta+ikx_s}~, \qquad
        \hat\lambda_{\ell,k} = e^{ik\hat x_s/2}e^{i\ell\theta}e^{ik\hat x_s/2}~.
\end{equation}
Let $\Phi$ be the relative phase between the two orders of multiplication. Using Eq.~\eqref{eq:angular-matrix} we obtain
\begin{equation}\label{eq:rotorproduct}
    \hat\lambda_{\ell,k}\hat\lambda_{\ell',k'}
        = e^{i\Phi/2}\hat\lambda_{\ell+\ell',k+k'}~, \qquad
        \Phi = \frac{\ell k'-\ell' k}{k_F}~.
\end{equation}
Interchanging the two factors reverses the sign of $\Phi$. The relative phase $\Phi$ is the oriented area spanned by the two translations in the measure $k_F\,dx_s\,d\theta$ preserved by the APDs. Comparing with Eq.~\eqref{eq:apd-bracket}, we find
\begin{equation}\label{eq:sinealgebra}
        \{\lambda_{\ell,k},\,\lambda_{\ell',k'}\} = \Phi\,\lambda_{\ell+\ell',k+k'}~, \qquad \frac{1}{i}[\hat\lambda_{\ell,k},\,\hat\lambda_{\ell',k'}]= 2\sin\!\left(\frac{\Phi}{2}\right)\hat\lambda_{\ell+\ell',k+k'}~.
\end{equation}

Equation~\eqref{eq:sinealgebra} gives the magnetic translation algebra on the cylinder and reduces to the APD algebra for $|\Phi|\ll1$. The fermion bilinears obey the same algebra since both operators commute with $\hat f_0$ and the Schwinger term~\eqref{eq:schwinger} vanishes.

In particular, for the angular harmonic $e^{i\ell\theta}$ and a transverse Fourier component $e^{ikx_s}$ we have
\begin{equation}\label{eq:basic-sine}
    [e^{i\ell\theta},\,e^{ik\hat x_s}]
        = 2i\sin\!\left(\frac{\ell k}{2k_F}\right)
        e^{ik\hat x_s/2}e^{i\ell\theta}e^{ik\hat x_s/2}~.
\end{equation}
The Poisson approximation requires $|\ell k|\ll k_F$. At $|\ell k|=2\pi k_F$ the commutator vanishes while the Poisson bracket remains finite.

The restriction to $p=k_F$ is possible here because both generators commute with $p$. In the dynamics of the wave the radial dependence has to be retained until after taking the commutator. For instance, $v_F(p-k_F)$ vanishes on the Fermi surface but gives the entire velocity of the wave through $\{\!\{x_n,p-k_F\}\!\}=1$.

\section{The mixed algebra in arbitrary dimensions}\label{sec:higher}

In $d$ dimensions a free orbit at the Fermi energy is specified by a point on the Fermi surface and the $d-1$ components of position transverse to the Fermi velocity. We first take the Berry curvature to vanish.

\subsection{The transverse phase space}\label{sec:rank}

Let $\p_F(\theta)$ be the Fermi momentum at the point with local coordinates $\theta_a$, $a=1,\ldots,d-1$. We sum over repeated surface indices. The relative phase of plane waves at neighboring points defines the variables $L_a$ conjugate to $\theta_a$,
\begin{equation}\label{eq:hd-tangents}
    \x\cdot d\p_F = -L_a\,d\theta_a~, \qquad L_a = -\x\cdot\frac{\partial\p_F}{\partial\theta_a}~.
\end{equation}
Since $\mathbf{v}_F\cdot\partial_{\theta_a}\p_F=0$, the $L_a$ fix the transverse position and are constant along the orbit.

The sign in Eq.~\eqref{eq:hd-tangents} is chosen so that on a circle $L_\theta=-k_F x_s=L_z$. More generally, at fixed energy,
\begin{equation}\label{eq:hd-oneform}
    \p_F\cdot d\x = d(\p_F\cdot\x)+L_a\,d\theta_a~.
\end{equation}
To represent $\hat L_a$ on momentum wave functions we change variables from $\p$ to $(\epsilon,\theta_1,\ldots,\theta_{d-1})$ and absorb the square root of the absolute Jacobian $\left|\det\frac{\partial\p}{\partial(\epsilon,\theta_1,\ldots,\theta_{d-1})}\right|$ into the wave function. With derivatives taken at fixed energy, Eq.~\eqref{eq:mixed-local} gives locally
\begin{equation}\label{eq:hd-canonical}
    \begin{aligned}
        \hat L_a &= -i\partial_{\theta_a}~, & [\theta_a,\,\hat L_b] &= i\delta_{ab}~, \\[3pt]
        {}[\theta_a,\,\theta_b] &= 0~, & [\hat L_a,\,\hat L_b] &= 0~.
    \end{aligned}
\end{equation}
In general the $\hat L_a$ need not be components of the angular momentum.

On each nearby surface of constant energy a Hermitian function of $\theta_a$ and $\hat L_a$ generates a unitary transformation $V$ within that surface. Thus $V$ commutes with $\hat f_0$ and $U\to UV$ is a gauge transformation~\eqref{eq:right-gauge} in any dimension. Let $\lambda_1$ and $\lambda_2$ be the symbols of two such generators on the Fermi surface. Their Poisson bracket is
\begin{equation}\label{eq:hd-poisson}
    \{\lambda_1,\,\lambda_2\}
        = \partial_{\theta_a}\lambda_1\,\partial_{L_a}\lambda_2
        -\partial_{L_a}\lambda_1\,\partial_{\theta_a}\lambda_2~.
\end{equation}
In two dimensions let $\theta$ be any regular coordinate along the Fermi contour, $\vect s$ an oriented unit tangent and $x_s=\vect s\cdot\x$. Equations~\eqref{eq:hd-tangents} and~\eqref{eq:hd-canonical} give
\begin{equation}\label{eq:contour-pair}
    L_\theta = -x_s\,\vect s\cdot\partial_\theta\p_F~, \qquad
    [\hat x_s,\,\theta] = \frac{i}{\vect s\cdot\partial_\theta\p_F}~.
\end{equation}
The invariant area element is $|\partial_\theta\p_F|\,dx_s\,d\theta$. On a circular contour parametrized by the polar angle we recover Eq.~\eqref{eq:apd-bracket}. In higher dimensions the transformations must preserve the canonical brackets of all $d-1$ pairs. Volume preservation alone is insufficient.

\textit{The Moyal bracket.} In a given coordinate system we can Weyl order functions of the pairs in Eq.~\eqref{eq:hd-canonical}. Their commutator divided by $i$ is represented by the ordinary Moyal bracket,
\begin{equation}\label{eq:hd-moyal}
    \{\!\{\lambda_1,\,\lambda_2\}\!\}
        = 2\lambda_1\sin\!\left[\frac{1}{2}\left(
        \overleftarrow{\partial}_{\theta_a}\overrightarrow{\partial}_{L_a}
        -\overleftarrow{\partial}_{L_a}\overrightarrow{\partial}_{\theta_a}
        \right)\right]\lambda_2~.
\end{equation}
For a circular Fermi surface, substituting $L_\theta=-k_F x_s$ and expanding the sine to first order gives the APD bracket~\eqref{eq:apd-bracket}.

Let $\ell=(\ell_1,\ldots,\ell_{d-1})$ denote the Fourier labels conjugate to the coordinates $\theta_a$, and let $\Delta_a$ be the shifts of these coordinates. Take $\lambda_1=e^{i\ell_a\theta_a}$ and $\lambda_2=e^{-i\Delta_a L_a}$. The corresponding operators shift $L_a$ by $\ell_a$ and $\theta_a$ by $\Delta_a$, respectively. We find
\begin{equation}\label{eq:hd-sine}
    \{\!\{\lambda_1,\,\lambda_2\}\!\} = 2\sin\!\left(\frac{\ell_a\Delta_a}{2}\right)\lambda_1\lambda_2~.
\end{equation}
For a transverse wave number $k$ on a circular Fermi surface, $\Delta_\theta=k/k_F$ gives Eq.~\eqref{eq:basic-sine}. In higher dimensions the phase is the sum of the oriented areas in the $d-1$ conjugate planes.

Equation~\eqref{eq:hd-moyal} applies locally to operators on the transverse phase space at fixed energy. The wave itself also varies along the direction of propagation. To act on the wave we use Eq.~\eqref{eq:star} in the original Cartesian coordinates. Simply exponentiating the Poisson bracket after a nonlinear change of variables would in general omit derivatives of the local frame.

\subsection{Transverse translations and the shape of the Fermi surface}

Consider one Fourier component $F(\p)=\exp[i\ell_a\theta_a(\p)]$ of a real perturbation of the dispersion. As in Eq.~\eqref{eq:frame}, we take $\theta_a$ to be constant along each normal. Let $\mathbf r_\ell$ be the gradient of the phase of this harmonic with respect to momentum, evaluated on the Fermi surface. Since $\hat x_i=i\partial_{p_i}$,
\begin{equation}\label{eq:hd-vertex}
    r_{\ell i} = \ell_a\,\partial_{p_i}\theta_a~, \qquad [\hat x_i,\,F] = -r_{\ell i} F~, \qquad \vect{n}\cdot\mathbf{r}_\ell = 0~.
\end{equation}
A packet narrow in momentum is translated by $-\mathbf{r}_\ell$ evaluated at its center. Since $\mathbf{r}_\ell\cdot\partial_{\theta_a}\p_F=\ell_a$ by Eq.~\eqref{eq:mixed-local}, this increases $L_a$ by $\ell_a$.

For an incident wave with wave vector $\q$ we take $q\to0$ at fixed $\ell_a q$. At $\p=\p_F$ we have
\begin{equation*}
    F(\p\pm\q/2) = F(\p)\exp\!\left(\pm\frac{i}{2}\q\cdot\mathbf{r}_\ell\right)+o(1)~.
\end{equation*}
Second derivatives of the phase enter at order $\ell_a q^2$. The momentum transfer induces the coordinate shifts $\Delta_a=\q\cdot\partial_\p\theta_a$ to first order. Thus the sum of oriented areas $\ell_a\Delta_a$ in Eq.~\eqref{eq:hd-sine} is the phase difference $\q\cdot\mathbf{r}_\ell$.

Consider the response to $a(t)F(\p)$ of integrated strength $a=\int dt\,a(t)$. The incident wave produces a coherence between the plane waves of momenta $\p_\pm=\p\pm\q/2$, namely $\delta f_\q(\p)=\<\p_+|\delta\hat f|\p_-\>$. Since $\hat F$ acts by multiplication in momentum space, the coherence changes by $-ia(\Delta_\q F)\,\delta f_\q(\p)$ to first order in $a$, with $\Delta_\q F$ defined in Eq.~\eqref{eq:fermi-step}. Across the layer $|p_n|=O(q)$ the phase $\q\cdot\mathbf r_\ell$ is independent of the normal coordinate $p_n$ to leading order. We take the incident field to be smooth across this layer. Integrating over $p_n$ and Fourier transforming in $\q$, we find the change $\delta_F k_F$ of the incident displacement $\delta k_F$,
\begin{equation}\label{eq:general-translation}
    \delta_F k_F(\x,\theta) = ia F(\p_F)\left[
        \delta k_F\!\left(\x-\frac{\mathbf{r}_\ell}{2},\theta\right)
        -\delta k_F\!\left(\x+\frac{\mathbf{r}_\ell}{2},\theta\right)\right]~.
\end{equation}
Expanding to first order in $\q\cdot\mathbf r_\ell$ gives the kinetic result for a plane wave.

In two dimensions the same factor $|\partial_\theta\p_F|$ that enters the APD measure fixes $|\mathbf{r}_\ell|=|\ell|/|\partial_\theta\p_F|$ by Eq.~\eqref{eq:contour-pair}.

For a spherical Fermi surface in $d$ dimensions put $\vect n=\p/p$, $x_n=\vect n\cdot\x$ and $x_{s i}=x_i-n_i x_n$. The tensor $\delta_{ij}-n_i n_j$ projects onto the tangent plane. Symmetrizing products with $\hat x_i=i\partial_{p_i}$ gives
\begin{equation}\label{eq:hd-ops}
    \hat x_n = i\left(\partial_p+\frac{d-1}{2p}\right)~, \qquad
        \hat x_{s i} = i\left[(\delta_{ij}-n_i n_j)\partial_{p_j}-\frac{d-1}{2p}n_i\right]~.
\end{equation}
Using $\partial_{p_i}n_j=(\delta_{ij}-n_i n_j)/p$ we obtain
\begin{equation}\label{eq:hd-projector}
    \begin{aligned}
        {}[\hat x_n,\,p] &= i~, & [\hat x_n,\,n_j] &= 0~, \\[3pt]
        {}[\hat x_{s i},\,p] &= 0~, & [\hat x_{s i},\,n_j] &= \frac{i}{p}(\delta_{ij}-n_i n_j)~.
    \end{aligned}
\end{equation}
The projector in the last commutator has rank $d-1$. Differentiating the projector itself gives
\begin{equation}\label{eq:hd-position}
    [\hat x_n,\,\hat x_{s i}] = -\frac{i}{p}\hat x_{s i}~, \qquad
        [\hat x_{s i},\,\hat x_{s j}] = \frac{i}{p}(n_i\hat x_{s j}-n_j\hat x_{s i})~.
\end{equation}
The projected Cartesian coordinates thus fail to commute because the transverse plane depends on $\p$, even though the $\hat L_a$ commute.

For a general Fermi surface extend $\vect n=\mathbf{v}_F/v_F$ constantly along each normal. At a given point let $\vect s_a$ be unit vectors along the principal directions and $x_{s_a}=\vect s_a\cdot\x$. The principal curvatures $\kappa_a$ satisfy $(\vect s_a\cdot\partial_\p)\vect n=\kappa_a\vect s_a$ with no sum over $a$. Hence
\begin{equation}\label{eq:curv-mixed}
    [\hat x_n,\,n_j] = 0~, \qquad [\hat x_{s_a},\,n_j] = i\,\kappa_a(s_a)_j~.
\end{equation}
On a sphere with the outward normal all the curvatures are $1/k_F$. In a flat direction the normal does not turn to first order, although the tangential momentum is still conjugate to the corresponding position.

In two dimensions we now choose $\theta$ to be the angle of the normal $\vect n_\theta=(\cos\theta,\sin\theta)$, which can differ from the polar angle of $\p_F$. Let $\vect s_\theta=\partial_\theta\vect n_\theta$ and $q_s=\vect s_\theta\cdot\q$. The signed curvature $\kappa$ is the rate of change of $\theta$ per unit arc length along $\vect s_\theta$,
\begin{equation}\label{eq:turning-angle}
    \vect{s}_\theta\cdot\partial_\p\theta = \frac{1}{v_F}(s_\theta)_i(s_\theta)_j\,\partial_{p_i}\partial_{p_j}\epsilon = \kappa~.
\end{equation}
For $\kappa\ne0$, Eq.~\eqref{eq:hd-tangents} gives $L_\theta=-x_s/\kappa$. The same curvature enters the area element $dx_s\,d\theta/|\kappa|$ preserved by the APDs and the commutator $[\hat x_s,\theta]=i\kappa$. For a perturbation $F=e^{i\ell\theta}$ constant along the normals, Eq.~\eqref{eq:hd-vertex} gives
\begin{equation}\label{eq:normal-angle-response}
    \mathbf{r}_\ell = \ell\kappa\,\vect{s}_\theta~, \qquad \q\cdot\mathbf{r}_\ell = \ell\kappa q_s~.
\end{equation}

In a crystalline metal the curvature generally varies along the Fermi contour, so the same harmonic samples different transverse distances at different points. In an isolated nondegenerate Bloch band at zero field the Berry connection $\mathcal A_i$ of Sec.~\ref{sec:wave-berry} enters the projected position operator $\hat x_i=i\partial_{p_i}+\mathcal A_i(\p)$. Since $\mathcal A_i(\p)$ commutes with $F(\p)$, the mixed commutator in Eq.~\eqref{eq:hd-vertex} still gives the separation $|\ell\kappa|$. For related work on the geometry of Fermi surfaces and Bloch bands see Refs.~\cite{tamgeometry,skyrmion}.

\section{Quantum corrections at large angular momentum}\label{sec:response}

Consider a spatially uniform change of the dispersion $\delta\epsilon(t,\p)=a(t)F(\p)$ with arbitrary time dependence $a(t)$. Using the phase-space pairing~\eqref{eq:pairing}, we write its contribution $S_F$ to the action~\eqref{eq:phaseaction} as
\begin{equation}\label{eq:angular-coupling}
    S_F = -\int dt\,a(t)\<f,F\>~, \qquad f = u\star f_0\star u^{-1}~.
\end{equation}
For free fermions $F(\p)$ commutes with $\epsilon(\p)$, so the evolution relative to free propagation depends only on $a=\int dt\,a(t)$. For real $F$ the unitary transformation $V=e^{-iaF(\p)}$ preserves $\hat f_0$ and acts on a wave by $U\to VU$~\eqref{eq:apd-two-actions}. Since $\{\!\{f_0,F\}\!\}=0$, the term linear in $\phi$ vanishes. Equation~\eqref{eq:distribution-expansion} and cyclicity of the trace give the quadratic term $S_F^{(2)}$,
\begin{equation}\label{eq:angular-boson}
    S_F^{(2)} = -\frac{1}{2}\int dt\,a(t) \big\<\{\!\{f_0,\,\phi\}\!\},\{\!\{\phi,\,F\}\!\}\big\>~.
\end{equation}

\subsection{Coupling to an angular harmonic}\label{sec:nonlinear-coupling}

For an isotropic dispersion in two dimensions let $\theta$ be the polar angle of $\p$. We take the angular harmonic $F=e^{i\ell\theta}$ to be independent of $p$ near $k_F$. A real perturbation is obtained by combining the $\pm\ell$ harmonics.

To leading order in spatial derivatives, the first Moyal bracket in Eq.~\eqref{eq:angular-boson} gives the Fermi surface displacement~\eqref{eq:deltaf}, while the second reduces to the Poisson bracket. Using $\partial_\p F=\vect s_\theta\,\partial_\theta F/p$, we have
\begin{equation}\label{eq:angular-poisson}
    \{\phi,\,F\}\big|_{p=k_F} = \frac{\partial_\theta F}{k_F}\,\partial_s\phi~, \qquad \partial_s = \vect{s}_\theta\cdot\partial_\x~.
\end{equation}
Adding this contribution to Eq.~\eqref{eq:surface-L} gives
\begin{equation}\label{eq:angular-action}
    S^{(2)} = -\frac{k_F}{2}\int dt\,d^2x\int_0^{2\pi}\frac{d\theta}{(2\pi)^2}\,
        \partial_n\phi\left(\partial_t+v_F\partial_n+a(t)\frac{\partial_\theta F}{k_F}\partial_s\right)\phi~.
\end{equation}
Varying $\phi$ and using Eq.~\eqref{eq:apd-bracket} we obtain
\begin{equation}\label{eq:angular-advection}
    (\partial_t+v_F\partial_n)\delta k_F
    =-\frac{a(t)}{k_F}\partial_\theta F\,\partial_s\delta k_F
    =\{a(t)F,\,\delta k_F\}~.
\end{equation}
The change in quasiparticle velocity $\delta\mathbf v=a(t)\vect s_\theta\,\partial_\theta F/k_F$ thus generates an APD acting on the incident wave.

\subsection{Range of validity of the long-wavelength expansion}

The two Moyal brackets in Eq.~\eqref{eq:angular-boson} involve different momentum scales. The first compares the occupations of the two states coupled by the wave. For a wave smooth in radial momentum we can expand this bracket after radial integration at $q\ll k_F$ (Sec.~\ref{sec:radial}). The second compares the values of $F$ at the same two momenta. Since each angular derivative of $F$ brings down a factor $i\ell$, we keep this bracket to all orders.

The Fourier component $\phi_\q(\p)e^{i\q\cdot\x}$ couples $\p_-=\p-\q/2$ to $\p_+=\p+\q/2$. Writing $\Delta_\q F$ for the difference of $F$ at these momenta as in Eq.~\eqref{eq:fermi-step}, we find from the Moyal product~\eqref{eq:star}
\begin{equation}\label{eq:vertex}
    \begin{aligned}
    \{\!\{\phi,\,F\}\!\}_\q &= i\phi_\q\,\Delta_\q F(\p)\\
        &=i\phi_\q\left[\q\cdot\partial_\p+\frac{1}{24}(\q\cdot\partial_\p)^3+\cdots\right]F~.
    \end{aligned}
\end{equation}
The first term reproduces the velocity correction in Eq.~\eqref{eq:angular-advection}. With normal and tangential components $q_n=\vect n_\theta\cdot\q$ and $q_s=\vect s_\theta\cdot\q$, respectively, we have
\begin{equation}\label{eq:angular-derivative}
    \q\cdot\partial_\p=q_n\partial_p+\frac{q_s}{p}\partial_\theta~, \qquad
    \partial_\theta q_n=q_s~, \qquad \partial_\theta q_s=-q_n~.
\end{equation}
It follows that the first correction is
\begin{equation}\label{eq:first-angular-correction}
    \frac{1}{24}(\q\cdot\partial_\p)^3F\Big|_{p=k_F}
        = \frac{i\ell q_s}{k_F}F\left[
        -\frac{\ell^2 q_s^2}{24 k_F^2}
        -\frac{i\ell q_nq_s}{4k_F^2}
        +\frac{3q_n^2-q_s^2}{12k_F^2}\right]~.
\end{equation}
At fixed $\ell$ all three terms in brackets are of order $q^2$. As $q/k_F\to0$ at fixed $\ell q/k_F$, only the first remains finite. At each order the highest power of $\ell$ comes from letting every derivative act on $e^{i\ell\theta}$. Summing these terms gives
\begin{equation}\label{eq:leading-powers}
    \{\!\{\phi,\,F\}\!\}_\q = -2e^{i\ell\theta}\sin\!\left(\frac{\ell q_s}{2k_F}\right)\phi_\q~.
\end{equation}
This is the sine algebra of Eq.~\eqref{eq:basic-sine} with $k=q_s$. For $|\ell q_s|\ll k_F$ it reduces to the Poisson bracket in Eq.~\eqref{eq:angular-poisson}.

Restoring $\hbar$, we can write the argument of the sine as $\frac{\hbar\ell q_s}{2p_F}$, where $p_F=\hbar k_F$ is the Fermi momentum. At fixed $p_F$ and $\q$ the classical limit is nonuniform in $\ell$.

Let $\delta k_F(t,\q,\theta)$ denote the spatial Fourier component of the normal displacement. Using Eq.~\eqref{eq:leading-powers} and varying the quadratic action with respect to $\phi$, we find to first order in $a(t)$
\begin{equation}\label{eq:quantum-wave}
    \left[\partial_t+iv_Fq_n
        -2a(t)e^{i\ell\theta}\sin\!\left(\frac{\ell q_s}{2k_F}\right)\right]
        \delta k_F(t,\q,\theta) = 0~.
\end{equation}
The two terms in the variation are equal since the sine is odd in $\q$. Let the perturbation end at $t=0$. We denote the unperturbed amplitude at this time by $\delta k_F(\q,\theta)$. Factoring out $e^{-iv_Fq_nt}$ and integrating Eq.~\eqref{eq:quantum-wave} to first order in $a=\int dt\,a(t)$, we find
\begin{equation}\label{eq:translation}
    \delta_F k_F(0,\q,\theta) = 2a\,e^{i\ell\theta}\sin\!\left(\frac{\ell q_s}{2k_F}\right) \delta k_F(\q,\theta)~.
\end{equation}

The sine in Eq.~\eqref{eq:translation} has a simple origin. Under $V=e^{-iaF(\p)}$ the two plane waves of momenta $\p_\pm$ acquire a relative phase lag $\delta_{\rm lag}=a\Delta_\q F$. Let $\theta_\pm$ be their polar angles, $\theta_{\rm m}=(\theta_++\theta_-)/2$ and $\delta\theta=\theta_+-\theta_-$. For $F=\sin(\ell\theta)$ we obtain the exact result
\begin{equation}\label{eq:finite-phase}
    \frac{\delta_{\rm lag}}{a}
        =2\cos(\ell\theta_{\rm m})\sin\!\left(\frac{\ell\delta\theta}{2}\right)~.
\end{equation}
At $p=k_F$ and $\theta=0$ we have $\theta_{\rm m}=O((q/k_F)^2)$ and $\delta\theta=q_s/k_F+O((q/k_F)^3)$. In the scaling limit the phase lag thus reduces to $2a\sin\bigl(\frac{\ell q_s}{2k_F}\bigr)$. Combining the $\pm\ell$ harmonics in Eq.~\eqref{eq:translation} gives $\delta_F k_F=-i\delta_{\rm lag}\,\delta k_F$ in this direction. Fourier transformation in $q_s$ gives the finite difference in Eq.~\eqref{eq:intro-difference}.

For a grating of amplitude $2b$, $\phi=2b\cos(\q\cdot\x)$, Eq.~\eqref{eq:initial-displacement} gives $\delta k_F(\q,\theta)=ibq_n$. Returning to $F=e^{i\ell\theta}$ and including free propagation for $t>0$, we obtain
\begin{equation}\label{eq:signal}
    \delta_F k_F(t,\q,\theta) = 2iab\,q_n\,e^{i\ell\theta-iv_Fq_nt}\sin\!\left(\frac{\ell q_s}{2k_F}\right)~.
\end{equation}
The factor $q_n$ comes from the Schwinger term~\eqref{eq:schwinger-surface}, while the dependence on $q_s$ follows from the mixed commutator. For related work on nonlinear response in ballistic metals see Ref.~\cite{kane}.

\subsection{Angular harmonics of the displacement}\label{sec:channels}

Take $\q$ along the first axis, so that $q_n=q\cos\theta$ and $q_s=-q\sin\theta$. For $F=e^{i\ell\theta}$ we introduce the dimensionless variable $y=\frac{\ell q}{2k_F}$. Equation~\eqref{eq:signal} gives
\begin{equation*}
    \delta_F k_F(0,\q,\theta)=-2iabq\,e^{i\ell\theta}\cos\theta\sin(y\sin\theta)~.
\end{equation*}
For integer $\ell'$ let $\delta_F k_{F,\ell'}(t)$ be the coefficient of $e^{i\ell'\theta}$ in $\delta_F k_F(t,\q,\theta)$. We denote the difference in harmonic orders by $m=\ell'-\ell$ and the Bessel function of the first kind of order $m$ by $J_m$. Using $\partial_\theta\cos(y\sin\theta)=-y\cos\theta\sin(y\sin\theta)$ and integrating by parts, we obtain
\begin{equation}\label{eq:sector-even}
    \begin{aligned}
        \delta_F k_{F,\ell'}(0) &= \int_0^{2\pi}\frac{d\theta}{2\pi}\,e^{-i\ell'\theta}\,\delta_F k_F(0,\q,\theta)\\
        &=-\frac{2abq m}{y}\int_0^{2\pi}\frac{d\theta}{2\pi}\,e^{-im\theta}\cos(y\sin\theta)\\
        &=\begin{cases}
             -2abq m J_m(y)/y & m\ \text{even}~,\\
             0 & m\ \text{odd}~.
           \end{cases}
    \end{aligned}
\end{equation}
Only even $m$ contribute since $\cos(y\sin\theta)$ has period $\pi$. At small $y$ the leading harmonics are $\ell\pm2$, as in kinetic theory. At a positive zero of $J_2$ both vanish while $\ell\pm4$ remain finite.

\subsection{The angular integral}\label{sec:integral}

With $\q$ along the first axis the wave in direction $\theta$ acquires the phase $-v_Fqt\cos\theta$ during free propagation. For a complex frequency $\omega$ with $\operatorname{Im}\omega>0$ define the dimensionless frequency $z=\frac{\omega}{v_F q}$. With $m=\ell'-\ell$, the time transform of Eq.~\eqref{eq:signal} gives
\begin{equation}\label{eq:frequency-wave}
    \int_0^\infty dt\,e^{i\omega t}\,\delta_F k_{F,\ell'}(t)
        =-\frac{2ab}{v_F}\int_0^{2\pi}\frac{d\theta}{2\pi}\,
        e^{-im\theta}\sin(y\sin\theta)\,\frac{\cos\theta}{\cos\theta-z}~.
\end{equation}
The sine comes from the initial deformation and the pole at $z=\cos\theta$ from free propagation. Let $K_m(z)$ be the $m$th angular Fourier coefficient of the propagation factor $\frac{\cos\theta}{\cos\theta-z}$, taking the branch $\sqrt{z^2-1}\sim z$ at infinity. We find
\begin{equation}\label{eq:ang-K}
    K_m(z)=\int_0^{2\pi}\frac{d\theta}{2\pi}\,e^{-im\theta}\frac{\cos\theta}{\cos\theta-z}
    =\delta_{m0}-\frac{z}{\sqrt{z^2-1}}\left(z-\sqrt{z^2-1}\right)^{|m|}~.
\end{equation}
Writing $\cos\theta=(\cos\theta-z)+z$ gives the first term. In the second we can replace $e^{-im\theta}$ by $e^{i|m|\theta}$ by reflection. With $w=e^{i\theta}$ the only pole inside the unit circle is $w=z-\sqrt{z^2-1}$. For real frequencies we take the limit from above.

For integer $h$ the coefficient of $e^{ih\theta}$ in $\sin(y\sin\theta)$ is $-iJ_h(y)$ for odd $h$ and zero for even $h$. Substitution into Eq.~\eqref{eq:frequency-wave} gives
\begin{equation}\label{eq:angular-propagation}
    \int_0^\infty dt\,e^{i\omega t}\,\delta_F k_{F,\ell'}(t)
        =\frac{2iab}{v_F}\sum_{h\ {\rm odd}} J_h(y)\,K_{m-h}(z)~.
\end{equation}

The same angular integral occurs in the susceptibility of a free Fermi gas~\cite{klein,nematic}. Let $\theta_q$ be the polar angle of $\q$ and $\bar\theta=\theta-\theta_q$. For the response of one angular harmonic to a source in another, the change of variable from $\theta$ to $\bar\theta$ gives
\begin{equation*}
    \int_0^{2\pi}\frac{d\theta}{2\pi}\,e^{-i\ell'\theta}
        \frac{\cos\bar\theta}{\cos\bar\theta-z}\,e^{i\ell\theta}
        = e^{-im\theta_q}K_m(z)~.
\end{equation*}
When the source and the measured observable both have angular dependence $\cos(\ell\theta)$, we denote the dimensionless angular integral by $\Pi_\ell(z,\theta_q)$. In the long-wavelength limit at fixed $\ell$ and $z$ we obtain
\begin{equation}\label{eq:ang-closed}
    \begin{split}
        \Pi_\ell(z,\theta_q)
        &=\int_0^{2\pi}\frac{d\theta}{2\pi}\,\cos^2(\ell\theta)\,
            \frac{\cos\bar\theta}{\cos\bar\theta-z}\\[3pt]
        &=\frac12\big[K_0(z)+\cos(2\ell\theta_q)K_{2\ell}(z)\big]\\[3pt]
        &=\frac{1+\delta_{\ell0}}2-\frac{z}{2\sqrt{z^2-1}}
            \left[1+\cos(2\ell\theta_q)\left(z-\sqrt{z^2-1}\right)^{2|\ell|}\right]~.
    \end{split}
\end{equation}
At zero temperature the retarded susceptibility per unit area of the free gas is $-\frac{k_F}{2\pi v_F}\Pi_\ell$. Both vertices in Eq.~\eqref{eq:ang-closed} are evaluated at the mean momentum $\p$. In Eq.~\eqref{eq:frequency-wave} the angular harmonic acts on the two states $\p_\pm$, giving the dependence on $y=\frac{\ell q}{2k_F}$.

\section{Fuzzy sphere}\label{sec:sphere}

For fermions moving on a sphere of radius $R$ in real space, the Fermi surface at each point $\x$ is a circle of radius $k_F$ in the tangent momentum plane. At zero magnetic field the orbits are great circles. Each oriented great circle is specified by the direction of the angular momentum $\vect L=\x\times\p$, so the space of orbits is itself a sphere.

Let $\alpha$ be the azimuth of $\vect L$ about the $z$ axis. Since $L_z$ generates shifts of $\alpha$,
\begin{equation}\label{eq:sphere-area}
    \{\alpha,\,L_z\} = 1~.
\end{equation}
On the Fermi surface $|\vect L|=k_FR$, so the area element $d\alpha\,dL_z$ is $k_FR$ times the solid angle up to orientation. To recover the planar coordinates, consider an orbit near the north pole. At closest approach let $\theta$ be the azimuth of the horizontal momentum $\p=k_F\vect n_\theta$. Since $\x\cdot\p=0$, the projection of $\x$ onto the $xy$ plane gives the transverse offset $x_s\vect s_\theta$ from the polar axis. Taking the cross product gives
\begin{equation}\label{eq:great-circle}
    L_x+iL_y = i k_F\sqrt{R^2-x_s^2}\,e^{i\theta}~, \qquad L_z = -k_F x_s~.
\end{equation}
Thus $\alpha=\theta+\pi/2$ and Eq.~\eqref{eq:sphere-area} gives $\{x_s,\theta\}=1/k_F$, with area element $k_F\,dx_s\,d\theta$ as in Sec.~\ref{sec:apd}.

Upon quantization the sphere of directions of $\vect L$ becomes a fuzzy sphere~\cite{zhouhe}. At fixed orbital angular momentum $j$ there are $2j+1$ states with $L_z$ eigenvalues $-j,-j+1,\ldots,j$. The angular momentum operators obey
\begin{equation}\label{eq:fuzzy-sphere}
    \begin{aligned}
        {}[L_x,\,L_y] &= iL_z~, & [L_y,\,L_z] &= iL_x~, \\[3pt]
        {}[L_z,\,L_x] &= iL_y~, & \vect{L}^2 &= j(j+1)~.
    \end{aligned}
\end{equation}
The components of $\vect L$ generate the full matrix algebra on this multiplet. If it is filled, a unitary change of basis multiplies the Slater determinant by a phase, as in Eq.~\eqref{eq:right-gauge}. In the semiclassical limit smooth functions of $\vect L$ generate APDs of the sphere of orbits.

For $j>0$ and positive integer $\ell$ we use the raising operator $L_+=L_x+iL_y$ to define the spherical counterpart $\hat F$ of $e^{i\ell\theta}$ suggested by Eq.~\eqref{eq:great-circle},
\begin{equation}\label{eq:sphere-harmonic}
    \hat F = \left(\frac{-iL_+}{j}\right)^\ell~.
\end{equation}
In the planar limit $R\to\infty$ with $\frac{j}{k_FR}\to1$ at fixed $x_s$ and $\ell$, Eq.~\eqref{eq:great-circle} gives $e^{i\ell\theta}$ for the classical symbol of $\hat F$. At finite $j$, $[L_z,L_+]=L_+$ implies
\begin{equation}\label{eq:sphere-shift}
    [L_z,\,\hat F] = \ell\hat F~.
\end{equation}
Thus $\hat F$ raises the eigenvalue of $L_z$ by $\ell$ whenever it acts nontrivially. For a transverse Fourier component of wave number $k$, exponentiating the commutator gives
\begin{equation}\label{eq:sphere-sine}
    [\hat F,\,e^{-ikL_z/k_F}]
        = 2i\sin\!\left(\frac{\ell k}{2k_F}\right)
        e^{-i\frac{kL_z}{2k_F}}\hat F e^{-i\frac{kL_z}{2k_F}}~.
\end{equation}
This is the sine of Eq.~\eqref{eq:basic-sine}. The identification $x_s=-L_z/k_F$ is local, but the commutator holds on the whole multiplet. Since the largest eigenvalue of $L_z$ is $j$, $\hat F=0$ for $\ell>2j$.

\section{Conclusion}\label{sec:outlook}

In this paper we have derived a nonlinear bosonic action for a smooth Fermi surface of arbitrary shape from the fermionic partition function. Our construction reveals a hidden mixed noncommutative structure on the space of free orbits at the Fermi energy. In $d$ dimensions the $d-1$ components of position transverse to the Fermi velocity are conjugate to the tangential components of momentum. In two dimensions, area-preserving diffeomorphisms of this transverse phase space act as gauge transformations of the semiclassical action.

For a circular Fermi surface at zero magnetic field, each orbit is a straight line specified by its transverse position $x_s$ and direction $\theta$. These variables obey $[\hat x_s,\theta]=i/k_F$ locally. To linear order in the semiclassical theory, the displacement $\delta k_F=\partial_n\phi$ fixes $\phi$ up to a constant on each line. Since $\{x_s,\theta\}=1/k_F$, the integration constant $\lambda(x_s,\theta)$ is itself the generator of an area-preserving diffeomorphism of the space of lines.

Microscopically, this symmetry follows from the freedom to choose a basis for the occupied orbitals. Let $U$ excite a Fermi-surface wave. Acting first on the filled Fermi sea, $V=e^{-i\hat\lambda}$ leaves it unchanged up to a phase. Thus $U\to UV$ is a gauge transformation. In $VU$, the same $V$ acts on the wave. For $\lambda=aF(\theta)$ this gives the response to a spatially uniform change in the dispersion. For an angular harmonic of order $\ell$ and transverse wave number $q_s$, the quantum deformation of the APD algebra replaces $\ell q_s/k_F$ by $2\sin\bigl(\frac{\ell q_s}{2k_F}\bigr)$. In real space the response involves a finite difference over a transverse distance $|\ell|/k_F$. It would be interesting to calculate how the residue of the zero sound pole in a Fermi liquid depends on $\ell q/k_F$.

\begin{acknowledgments}
We thank Anna Biggs, Duncan Haldane, Zohar Komargodski, Sung-Sik Lee, Hong Liu, Juan Maldacena, Shinsei Ryu, Dam Thanh Son, Xiao-Gang Wen, Ali Yazdani, and Xiaoyuan Zhang for related discussions. We thank Xiao-Gang Wen for collaborations on related problems~\cite{duwen}, as well as for many discussions and participation in the early stages of the project. This work is supported, in part, by the Simons Collaboration on Ultra-Quantum Matter, which is a grant from the Simons Foundation (651446), and by the Gordon and Betty Moore Foundation through Grant GBMF14251 to the American Chemical Society for the ACS-Moore Postdoctoral Bridge Award in Quantum Materials. This work was performed in part at the Aspen Center for Physics, which is supported by a grant from the Simons Foundation (1161654, Troyer). We are particularly grateful to the Institute for Advanced Study, the Kavli Institute for Theoretical Physics, and the Simons Center for Geometry and Physics for their hospitality during the course of this work.
\end{acknowledgments}

\bibliography{references}

@incollection{haldane,
  author        = {Haldane, F. D. M.},
  title         = {{Luttinger}'s theorem and bosonization of the {Fermi} surface},
  booktitle     = {Perspectives in Many-Particle Physics},
  editor        = {Broglia, R. A. and Schrieffer, J. R.},
  pages         = {5--29},
  publisher     = {North-Holland},
  address       = {Amsterdam},
  year          = {1994},
  eprint        = {cond-mat/0505529},
  archivePrefix = {arXiv}
}

@article{castro,
  author        = {Castro Neto, A. H. and Fradkin, E.},
  title         = {Bosonization of {Fermi} liquids},
  journal       = {Phys. Rev. B},
  volume        = {49},
  pages         = {10877},
  year          = {1994},
  doi           = {10.1103/PhysRevB.49.10877},
  eprint        = {cond-mat/9307005},
  archivePrefix = {arXiv}
}

@article{ref3,
  author        = {Wen, X.-G.},
  title         = {Low-energy effective field theories of fermion liquids and the mixed {$U(1)\times\mathbb{R}^d$} anomaly},
  journal       = {Phys. Rev. B},
  volume        = {103},
  pages         = {165126},
  year          = {2021},
  doi           = {10.1103/PhysRevB.103.165126},
  eprint        = {2101.08772},
  archivePrefix = {arXiv}
}

@article{ref1,
  author        = {Delacr{\'e}taz, L. V. and Du, Y.-H. and Mehta, U. and Son, D. T.},
  title         = {Nonlinear bosonization of {Fermi} surfaces: {The} method of coadjoint orbits},
  journal       = {Phys. Rev. Research},
  volume        = {4},
  pages         = {033131},
  year          = {2022},
  doi           = {10.1103/PhysRevResearch.4.033131},
  eprint        = {2203.05004},
  archivePrefix = {arXiv}
}

@phdthesis{duthesis,
  author        = {Du, Yi-Hsien},
  title         = {{Field Theory of Quantum Matter}},
  school        = {University of Chicago},
  year          = {2024},
  month         = aug,
  doi           = {10.6082/uchicago.12949},
  url           = {https://doi.org/10.6082/uchicago.12949}
}

@article{rotons,
  author        = {Du, Y.-H. and Mehta, U. and Son, D. T.},
  title         = {Rotons in anyon superfluids},
  journal       = {J. High Energy Phys.},
  volume        = {03},
  pages         = {101},
  year          = {2021},
  doi           = {10.1007/JHEP03(2021)101},
  eprint        = {2012.07991},
  archivePrefix = {arXiv}
}

@article{kfwl,
  author        = {Kim, Y. B. and Furusaki, A. and Wen, X.-G. and Lee, P. A.},
  title         = {{Gauge-invariant response functions of fermions coupled to a gauge field}},
  journal       = {Phys. Rev. B},
  volume        = {50},
  pages         = {17917},
  year          = {1994},
  doi           = {10.1103/PhysRevB.50.17917},
  eprint        = {cond-mat/9405083},
  archivePrefix = {arXiv}
}

@article{sslee,
  author        = {Lee, S.-S.},
  title         = {{Low-energy effective theory of Fermi surface coupled with $U(1)$ gauge field in $2+1$ dimensions}},
  journal       = {Phys. Rev. B},
  volume        = {80},
  pages         = {165102},
  year          = {2009},
  doi           = {10.1103/PhysRevB.80.165102},
  eprint        = {0905.4532},
  archivePrefix = {arXiv}
}

@article{klw,
  author        = {Kim, Y. B. and Lee, P. A. and Wen, X.-G.},
  title         = {{Quantum Boltzmann equation of composite fermions interacting with a gauge field}},
  journal       = {Phys. Rev. B},
  volume        = {52},
  pages         = {17275},
  year          = {1995},
  doi           = {10.1103/PhysRevB.52.17275},
  eprint        = {cond-mat/9504063},
  archivePrefix = {arXiv}
}

@misc{tamgeometry,
  author        = {Tam, Pok Man and Sheffer, Yarden and Wu, Xiao-Chuan and Haldane, F. D. M. and Ryu, Shinsei},
  title         = {{Fermi} surface geometry from charge fluctuations in three-dimensional metals},
  year          = {2026},
  eprint        = {2605.13951},
  archivePrefix = {arXiv},
  primaryClass  = {cond-mat.mes-hall}
}

@misc{skyrmion,
  author        = {Du, Y.-H.},
  title         = {Controlled theory of skyrmion {Chern} bands in moir{\'e} quantum materials: {Quantum} geometry and collective dynamics},
  year          = {2026},
  eprint        = {2602.15016},
  archivePrefix = {arXiv}
}

@article{chen,
  author        = {Chen, S. and Delacr{\'e}taz, L. V.},
  title         = {Quantizing bosonized {Fermi} surfaces},
  journal       = {Phys. Rev. B},
  volume        = {113},
  pages         = {125150},
  year          = {2026},
  doi           = {10.1103/zdtz-mdtn},
  eprint        = {2510.07583},
  archivePrefix = {arXiv}
}

@article{tkachenko,
  author        = {Du, Y.-H. and Moroz, S. and Nguyen, D. X. and Son, D. T.},
  title         = {Noncommutative field theory of the {Tkachenko} mode: Symmetries and decay rate},
  journal       = {Phys. Rev. Research},
  volume        = {6},
  pages         = {L012040},
  year          = {2024},
  doi           = {10.1103/PhysRevResearch.6.L012040},
  eprint        = {2212.08671},
  archivePrefix = {arXiv}
}

@article{vortex,
  author        = {Du, Y.-H. and Lam, H. T. and Radzihovsky, L.},
  title         = {Quantum vortex lattice: {Lifshitz} duality, topological defects, and multipole symmetries},
  journal       = {Phys. Rev. B},
  volume        = {110},
  pages         = {035164},
  year          = {2024},
  doi           = {10.1103/PhysRevB.110.035164},
  eprint        = {2310.13794},
  archivePrefix = {arXiv}
}

@article{ncfqh,
  author        = {Du, Y.-H. and Mehta, U. and Son, D. T.},
  title         = {Noncommutative gauge symmetry in the fractional quantum {Hall} effect},
  journal       = {J. High Energy Phys.},
  volume        = {08},
  pages         = {125},
  year          = {2024},
  doi           = {10.1007/JHEP08(2024)125},
  eprint        = {2110.13875},
  archivePrefix = {arXiv}
}

@misc{graviton,
  author        = {Du, Y.-H.},
  title         = {Chiral graviton theory of fractional quantum {Hall} states},
  year          = {2025},
  eprint        = {2509.04408},
  archivePrefix = {arXiv}
}

@article{vpd,
  author        = {Du, Y.-H. and Mehta, U. and Nguyen, D. X. and Son, D. T.},
  title         = {Volume-preserving diffeomorphism as nonabelian higher-rank gauge symmetry},
  journal       = {SciPost Phys.},
  volume        = {12},
  pages         = {050},
  year          = {2022},
  doi           = {10.21468/SciPostPhys.12.2.050},
  eprint        = {2103.09826},
  archivePrefix = {arXiv}
}

@article{lifshitz,
  author        = {Du, Y.-H. and Xu, C. and Son, D. T.},
  title         = {Nonlinear {Lifshitz} photon theory in condensed matter systems},
  journal       = {Phys. Rev. B},
  volume        = {109},
  pages         = {035135},
  year          = {2024},
  doi           = {10.1103/PhysRevB.109.035135},
  eprint        = {2309.03946},
  archivePrefix = {arXiv}
}

@article{levitov,
  author  = {Levitov, L. S. and Lesovik, G. B.},
  title   = {Charge distribution in quantum shot noise},
  journal = {JETP Lett.},
  volume  = {58},
  number  = {3},
  pages   = {230--235},
  year    = {1993}
}

@article{wiegmann,
  author        = {Wiegmann, P. B.},
  title         = {{Multivalued functionals and geometrical approach for quantization of relativistic particles and strings}},
  journal       = {Nucl. Phys. B},
  volume        = {323},
  pages         = {311},
  year          = {1989},
  doi           = {10.1016/0550-3213(89)90144-2}
}

@article{sun,
  author        = {Sundaram, G. and Niu, Q.},
  title         = {Wave-packet dynamics in slowly perturbed crystals: {Gradient} corrections and {Berry}-phase effects},
  journal       = {Phys. Rev. B},
  volume        = {59},
  pages         = {14915},
  year          = {1999},
  doi           = {10.1103/PhysRevB.59.14915},
  eprint        = {cond-mat/9908003},
  archivePrefix = {arXiv}
}

@article{xiao,
  author        = {Xiao, D. and Chang, M.-C. and Niu, Q.},
  title         = {{Berry} phase effects on electronic properties},
  journal       = {Rev. Mod. Phys.},
  volume        = {82},
  pages         = {1959},
  year          = {2010},
  doi           = {10.1103/RevModPhys.82.1959},
  eprint        = {0907.2021},
  archivePrefix = {arXiv}
}

@article{prs,
  author        = {Parameswaran, S. A. and Roy, R. and Sondhi, S. L.},
  title         = {Fractional {Chern} insulators and the {$W_\infty$} algebra},
  journal       = {Phys. Rev. B},
  volume        = {85},
  pages         = {241308(R)},
  year          = {2012},
  doi           = {10.1103/PhysRevB.85.241308},
  eprint        = {1106.4025},
  archivePrefix = {arXiv}
}

@article{kane,
  author        = {Kane, C. L.},
  title         = {Quantized nonlinear conductance in ballistic metals},
  journal       = {Phys. Rev. Lett.},
  volume        = {128},
  pages         = {076801},
  year          = {2022},
  doi           = {10.1103/PhysRevLett.128.076801},
  eprint        = {2108.05870},
  archivePrefix = {arXiv}
}

@article{raman,
  author = {Duan, L.-M.},
  title = {Detecting Correlation Functions of Ultracold Atoms through {Fourier} Sampling of Time-of-Flight Images},
  journal = {Phys. Rev. Lett.}, volume = {96}, pages = {103201}, year = {2006},
  doi = {10.1103/PhysRevLett.96.103201}, eprint = {cond-mat/0511678}, archivePrefix = {arXiv}
}

@article{klein,
  author        = {Klein, A. and Maslov, D. L. and Pitaevskii, L. P. and Chubukov, A. V.},
  title         = {Collective modes near a {Pomeranchuk} instability in two dimensions},
  journal       = {Phys. Rev. Research},
  volume        = {1},
  pages         = {033134},
  year          = {2019},
  doi           = {10.1103/PhysRevResearch.1.033134},
  eprint        = {1908.04800},
  archivePrefix = {arXiv}
}

@article{nematic,
  author        = {Oganesyan, V. and Kivelson, S. A. and Fradkin, E.},
  title         = {Quantum theory of a nematic {Fermi} fluid},
  journal       = {Phys. Rev. B},
  volume        = {64},
  pages         = {195109},
  year          = {2001},
  doi           = {10.1103/PhysRevB.64.195109},
  eprint        = {cond-mat/0102093},
  archivePrefix = {arXiv}
}

@article{zhouhe,
  author        = {Zhou, Z. and He, Y.-C.},
  title         = {{3D conformal field theories with $\mathrm{Sp}(N)$ global symmetry on a fuzzy sphere}},
  journal       = {Phys. Rev. Lett.},
  volume        = {135},
  pages         = {026504},
  year          = {2025},
  doi           = {10.1103/xstj-xvcy},
  eprint        = {2410.00087},
  archivePrefix = {arXiv}
}

@article{ref2,
  author        = {Park, T. and Balents, L.},
  title         = {{An exact method for bosonizing the Fermi surface in arbitrary dimensions}},
  journal       = {SciPost Phys.},
  volume        = {16},
  pages         = {069},
  year          = {2024},
  doi           = {10.21468/SciPostPhys.16.3.069},
  eprint        = {2310.04636},
  archivePrefix = {arXiv}
}

@article{yewang,
  author        = {Ye, M. and Wang, Y.},
  title         = {{Coadjoint-orbit bosonization of a Fermi surface in a weak magnetic field}},
  journal       = {Phys. Rev. B},
  volume        = {112},
  pages         = {035113},
  year          = {2025},
  doi           = {10.1103/4yfv-jct8},
  eprint        = {2408.06409},
  archivePrefix = {arXiv}
}

@unpublished{duwen,
  author        = {Du, Yi-Hsien and Wen, Xiao-Gang},
  title         = {{Quantum Phase-Space Hydrodynamics of Fermi Surfaces and Quantum Hall States}},
  note          = {To appear}
}

@article{cylinder,
  author = {Zaletel, Michael P. and Mong, Roger S. K. and Pollmann, Frank},
  title = {Topological characterization of fractional quantum {Hall} ground states from microscopic {Hamiltonians}},
  journal = {Phys. Rev. Lett.},
  volume = {110}, pages = {236801}, year = {2013},
  doi = {10.1103/PhysRevLett.110.236801},
  eprint = {1211.3733}, archivePrefix = {arXiv}
}

\end{document}